\documentclass[draft]{agujournal2019}
\usepackage{graphicx,array}
\graphicspath{{./}}
\usepackage{url}
\usepackage{lineno}
\usepackage{amsmath}
\usepackage{amssymb}
\usepackage{booktabs}
\usepackage[inline]{trackchanges}
\usepackage{soul}
\usepackage{placeins}
\usepackage{float}
\usepackage{dsfont}

\journalname{Space Weather}

\begin{document}
\setlength{\RaggedRightRightskip}{0pt plus 4em}
\RaggedRight
\raggedbottom

\title{Solar Energetic Particle Return Levels, Geomagnetic Access, and Proton Exposure Across Satellite Orbits}

\authors{D. Bor\affil{1,2}, E. J. Oughton\affil{1,2}, R. S. Weigel\affil{1,2}, and D. Thomas\affil{2}}

\affiliation{1}{Department of Geography and Geoinformation Sciences, George Mason University, Fairfax, VA}
\affiliation{2}{Space Weather Lab, George Mason University, Fairfax, VA}

\correspondingauthor{E. J. Oughton}{eoughton@gmu.edu}

\begin{keypoints}
\item The 90\% confidence interval for the 100-year omnidirectional event fluence above 30~MeV is 1.9--8.0 billion protons per square centimeter
\item Across cutoff estimates, 73--84\% of proton fluence above 30~MeV reached geosynchronous orbit, versus 63--74\% with the proton peak 8~h later
\item In two storms, calculated proton cutoff latitudes were a median of 5--7 degrees closer to the poles than satellite measurements indicated

\end{keypoints}

\begin{abstract}
Solar energetic particles (SEPs) pose a threat to spacecraft and their electronic systems, particularly during geomagnetic disturbances when these particles can reach regions normally shielded by Earth's magnetic field. In this work, we analyze the exposure of the growing satellite fleet to SEPs using observations of 299 historical events over approximately 50 years. We find that the exposure of satellites in each orbit depends on the storm phase during which the proton flux peaks. For isotropic arrival, the estimated proton fluence above 30~MeV for a 100-year SEP event is $4.39\times10^9$ protons cm$^{-2}$ (90\% bootstrap interval, $[1.86\text{--}7.96]\times10^9$ protons cm$^{-2}$). Using geomagnetic conditions from the July 2000 Bastille Day storm, we assessed proton access for up to 13,448 satellites at 5 storm phases and estimated the fluence for 48 orbital configurations. We then delayed the scaled proton profile by 8~h so that the proton flux peaked while the interplanetary magnetic field was strongly southward. Compared with the original timing, the fraction of incident fluence above 30~MeV reaching geosynchronous orbit was lower (0.630--0.745 versus 0.733--0.839), while in medium Earth orbit it was higher (0.207--0.352 versus 0.177--0.249). During the May 2024 storm, our maps of 30~MeV proton access agreed with NAIRAS over 92\% of the area compared. The transmitted proton spectra can be used to assess satellite vulnerability and the economic consequences of service interruptions.
\end{abstract}

\clearpage
\section*{Plain Language Summary}

Strong solar storms can send high-energy protons toward Earth, and these particles can damage the electronics aboard satellites used for navigation, communications, and weather forecasting. Earth's magnetic field shields satellites from many of these protons, but the protection it offers varies with the satellite's orbit and changes during a storm. Using measurements from 299 solar particle events over approximately 50 years, we estimated the severity of an event expected to occur once every 100 years, on average. In our first simulation, about 79\% of the high-energy protons we studied could reach geosynchronous orbit, where satellites circle Earth once a day. In low Earth orbit, the corresponding estimate was 19\%. When we delayed the arrival of the protons by 8 hours, fewer reached geosynchronous orbit, while more reached medium Earth orbit. Satellite operators could use these estimates to examine how changes in storm timing and severity affect radiation exposure across their fleets. Furthermore, by combining these estimates with information on the sensitivity of spacecraft electronics to radiation, operators could assess the likelihood of satellite damage and the potential economic consequences of service interruptions.

\clearpage
\section{Introduction}
\label{sec:introduction}

Solar energetic particles (SEPs), primarily energetic protons, heavy ions, and electrons accelerated during coronal mass ejections (CMEs) and solar flares, are a primary hazard to space-based systems \cite{petersen2007radiation, koga2007effects, pulkkinen_space_2007}. When these particles penetrate spacecraft materials, they contribute to total ionizing dose and displacement damage, trigger single-event effects (SEEs) in electronics, and produce charging that can disrupt satellite operation \cite{petersen2007radiation, koga2007effects, baker_satellite_2001, whitman_review_2023}.

Satellite vulnerability to SEP exposure depends on geomagnetic shielding, which varies with orbital position and with the configuration of the magnetospheric field during a storm. Particle rigidity, the momentum per unit charge (GV), determines whether a proton can overcome the local magnetic barrier and reach a given orbital location. For a given direction of arrival, the lower geomagnetic cutoff $R_{\mathrm{l}}$ is the minimum rigidity for which this occurs, while the effective cutoff $R_{\mathrm{c}}$ accounts for the range of rigidities over which allowed and forbidden trajectories alternate \cite{smart2006geomagnetic,larsen_otso_2023}. Under quiet conditions, Earth's magnetic field deflects particles below $R_{\mathrm{l}}$ and protects equatorial latitudes, while during intense geomagnetic storms this shielding erodes and SEPs gain access to orbital regions that are shielded under quiet conditions \cite{smart_review_2005}.

Estimating satellite vulnerability requires characterizing both proton access to the spacecraft and the response of its electronic components after exposure. Because geomagnetic shielding varies with orbital position and geomagnetic conditions, particle tracing is used to determine which protons can reach a spacecraft at a given location and time \cite{smart2006geomagnetic,larsen_otso_2023}. The transmitted proton spectrum is then combined with measured or modeled component response functions to estimate radiation effects such as single-event upsets (SEUs) and accumulated dose \cite{petersen_seu_1998,hansen_review_2024}. Contemporary studies often assess the links of this impact chain separately. For example, SEP occurrence and spectral characteristics are examined in solar and heliospheric physics, geomagnetic access in magnetospheric physics, and component response in radiation effects engineering. This separation makes it difficult to estimate consistently how an extreme SEP event reaches satellites across different orbits, and to provide the exposure information needed for subsequent analysis of component failure, service disruption, and economic consequences \cite{bor_fleet_2026}.

While previous studies have examined the effects of space weather on electricity transmission infrastructure in the United States \cite{bor_grid_2026,oughton_2026_major,verma_virginia_2026,wilkerson_gic_2026} and New Zealand \cite{oughton_new_zealand_2026}, we focus on proton exposure across satellite orbits. We combine extreme-value estimates of SEP flux and fluence from approximately 50 years of observations with orbit propagation, geomagnetic cutoff calculations, and transmitted proton fluence. This research addresses two questions that are relevant to satellite operators and space weather forecasters:

\begin{enumerate}
    \item What SEP peak fluxes and event fluences correspond to a 100-year return period?
    \item How sensitive is the transmitted proton fluence in the sampled satellite orbits to orbital regime, magnetic local time, storm phase, relative timing of the SEP event and geomagnetic disturbance, and the representation of Earth's magnetic field?
\end{enumerate}

\clearpage
\section{Background}
\label{sec:background}

\subsection{Solar energetic particles and magnetospheric response}

SEP events originate from two distinct acceleration processes, namely CME-driven shock acceleration and magnetic reconnection in solar flares. Interplanetary shocks driven by CMEs produce large gradual events that can persist for long periods and deliver high proton fluences \cite{desai_large_2016, ryan_solar_2000}. Magnetic reconnection in solar flares produces shorter, electron-rich impulsive events that are generally lower in intensity \cite{reames_solar_1995, lin_relationship_2005}. Gradual SEP events are of particular concern for spacecraft radiation exposure, as the fluence carried by protons at high energies can vary by several orders of magnitude depending on event intensity and solar cycle phase \cite{desai_large_2016, baker_solar_2008}. The extent to which these particles penetrate the magnetosphere is quantified through cutoff rigidity. Measurements during the September 2017 event showed that proton penetration at high altitude depends on particle energy, spacecraft location, and direction of incidence. The same study found that measurements at low altitude constrained the geomagnetic cutoff more reliably than the cutoff models tested for applications at high altitudes \cite{obrien_solar_2018}. During geomagnetic storms, more protons can reach satellites in low Earth orbit (LEO). For example, \citeA{girgis_geomagnetic_2023} estimated higher accumulated doses and single-event upset rates during storms than under quiet conditions.

\subsection{Geomagnetic shielding and orbital exposure}

The inner Van Allen belt extends from the upper atmosphere to $\sim$10,000~km, while the outer belt extends from approximately 3 to 6 Earth radii ($R_E$). Their geometry causes particle exposure to vary with altitude and orbit \cite{lanzerotti_space_2017}. For SEPs, access at low and middle geomagnetic latitudes is largely controlled by geomagnetic shielding, often quantified by cutoff rigidity \cite{freeman_specifying_2001,smart_fifty_2009}. During geomagnetic storms, this shielding weakens as the magnetosphere is compressed and current systems intensify, thereby allowing SEPs to penetrate regions that are typically inaccessible. Case studies show that reductions in cutoff rigidity can be rapid and substantial, ranging from approximately 1.0 to 1.8~GV in major storms and varying on short timescales in response to changes in solar wind dynamic pressure, interplanetary magnetic field (IMF), and the ring current \cite{kress_solar_2010, danilova_mapping_2019, kichigin_variations_2018, adriani_pamelas_2016}.

The cutoff response during a storm also varies with magnetic local time. Observations indicate that dayside and nightside cutoff boundaries can shift in opposite directions during storm main phases, producing strong asymmetries between the dayside and nightside that fixed latitude thresholds miss \cite{nesse_tyssoy_cutoff_2015, chu_geomagnetic_2016}. Using riometer observations, \citeA{heino_observational_2020} found that fixed cutoff latitudes (for example, 60$^\circ$ geomagnetic latitude) can lead to systematic errors in estimates of the area exposed to lower energy protons.

\subsection{Reference solar energetic particle environments and benchmark scenarios}

The Emission of Solar Protons (ESP) model estimates event fluence and cumulative mission fluence for selected mission durations and confidence probabilities \cite{xapsos_probability_1999,xapsos_probability_2000}. Moreover, the Prediction of Solar Particle Yields for Characterizing Integrated Circuits (PSYCHIC) model extends the ESP approach by including solar minimum conditions and by combining Interplanetary Monitoring Platform (IMP) and Geostationary Operational Environmental Satellite (GOES) observations over a wider proton energy range \cite{xapsos_model_2004}. The fluence accumulated over a mission includes contributions from all SEP events during that period.

The Solar Energetic Particle Environment Modelling (SEPEM) data set from the European Space Agency (ESA) includes proton measurements from individual SEP events \cite{crosby_sepem_2015}. Using SEPEM data, the developers of the Solar Accumulated and Peak Proton and Heavy Ion Radiation Environment (SAPPHIRE) model estimated cumulative fluence, the fluence of the largest solar particle event, and spectra of peak flux for protons, helium, and heavier ions \cite{jiggens_updated_2018,jiggens_sapphire_2018}. In the Cosmic Ray Effects on Micro-Electronics 1996 (CREME96) code, however, the estimates for the worst week, worst day, and peak flux are based on the October 1989 event \cite{tylka_creme96_1997}.

Considerable uncertainty remains in estimates of SEP fluence and the disturbance storm time (Dst) index for the Carrington event and for other extreme scenarios \cite{cliver_extreme_2022,cliver_1859_2013,hapgood_development_2021}. In addition, calculations at aircraft altitudes during the October 1989 events show that cutoff suppression during storms can increase particle penetration to lower latitudes \cite{dyer_solar_2003}. While the peak flux and fluence describe the severity of an SEP event near Earth, the fraction of the incident fluence reaching a satellite also depends on its position and the geomagnetic conditions during the event.

\section{Data and Methods}
\label{sec:method}

\subsection{SEP observations and event catalog}
\label{method:sep-observations}
\label{results:sep}

The proton flux measurements from July 1974 to April 2025 are used in this study. These include measurements at 5-minute intervals from ESA's SEPEM Reference Data Set v3.2 for July 1974 through December 2017 \cite{crosby_sepem_2015}, the GOES-15 Space Environment Monitor for January 2018 through 3 March 2020 \cite{noaa_goes15_sem}, and the GOES-16 Solar and Galactic Proton Sensor for November 2020 through April 2025 \cite{noaa_goes16_sgps}.

For GOES-16, the integral proton flux is calculated over the measured energy intervals using 5, 10, 30, 50, and 100~MeV as lower limits of integration and 404~MeV as the upper limit. Furthermore, the flux above 500~MeV measured by channel P11 is added to each estimate.

Since the SEPEM proton fluxes are already calibrated, we use them as a reference for calibrating the GOES-15 and GOES-16 fluxes using simultaneous measurements from September 2017, when observations from all three sources are available. For each satellite and energy threshold, we pair valid GOES observations with the corresponding SEPEM observations and determine the calibration factor that minimizes the sum of squared differences between the corrected GOES and SEPEM fluxes. For the energy thresholds of 5, 10, 30, 50, and 100~MeV, the calibration factors for the reconstructed GOES-16 fluxes are 1.060, 1.377, 1.083, 0.826, and 0.726, respectively, while those for GOES-15 are 1.537, 1.289, 0.877, 0.704, and 0.535. The effective observation time at each energy threshold is 50.082 years after accounting for gaps in the measurements, the longest of which lasted 5,808 hours from 4 March through 31 October 2020.

We identify SEP events using the National Oceanic and Atmospheric Administration (NOAA) Space Weather Prediction Center threshold of 10 particle flux units (pfu) for protons above 10~MeV, where 1~pfu $=1$~proton~cm$^{-2}$~s$^{-1}$~sr$^{-1}$ \cite{noaa_space_weather_scales_2026}. An event begins with the first of a series of consecutive 5-minute measurements at or above 10~pfu. If the flux drops below 10~pfu for 12 hours or less before reaching the threshold again, we treat both intervals as one event, provided that no measurements are missing in between. This event selection process results in 299 events that meet the minimum duration of 30 minutes.

To check the timing and peak flux of the SEP events identified in this study, we compare our catalog with the CLEAR-SRAG operational catalog (version 2.0) \cite{clear_operational}. For events beginning between 3 February 1986 and 31 March 2025, we apply the same threshold of 10~pfu for protons above 10~MeV in both catalogs. We find that 213 of the 234 events in our catalog overlap at least one CLEAR-SRAG event, while 245 of the 261 CLEAR-SRAG events overlap at least one event in our catalog.

Since a single event in one catalog may overlap several events in the other, we compare peak fluxes only for events with a one-to-one correspondence. The median ratio of our peak flux above 10~MeV to the corresponding CLEAR-SRAG peak is 0.81 for the 152 events in the SEPEM period and 1.32 for the 30 events in the GOES-16 period.

Furthermore, we check the timing of the 247 peaks of at least 10~pfu above 10~MeV in the Geostationary Solar Energetic Particle (GSEP) catalog \cite{rotti_gsep} from 1986 through 2017. We find that 224 peaks occur within our event intervals, while extending each interval by 1~h at both ends adds only one peak.

\begin{figure}[H]
    \centering
    \includegraphics[width=\textwidth]{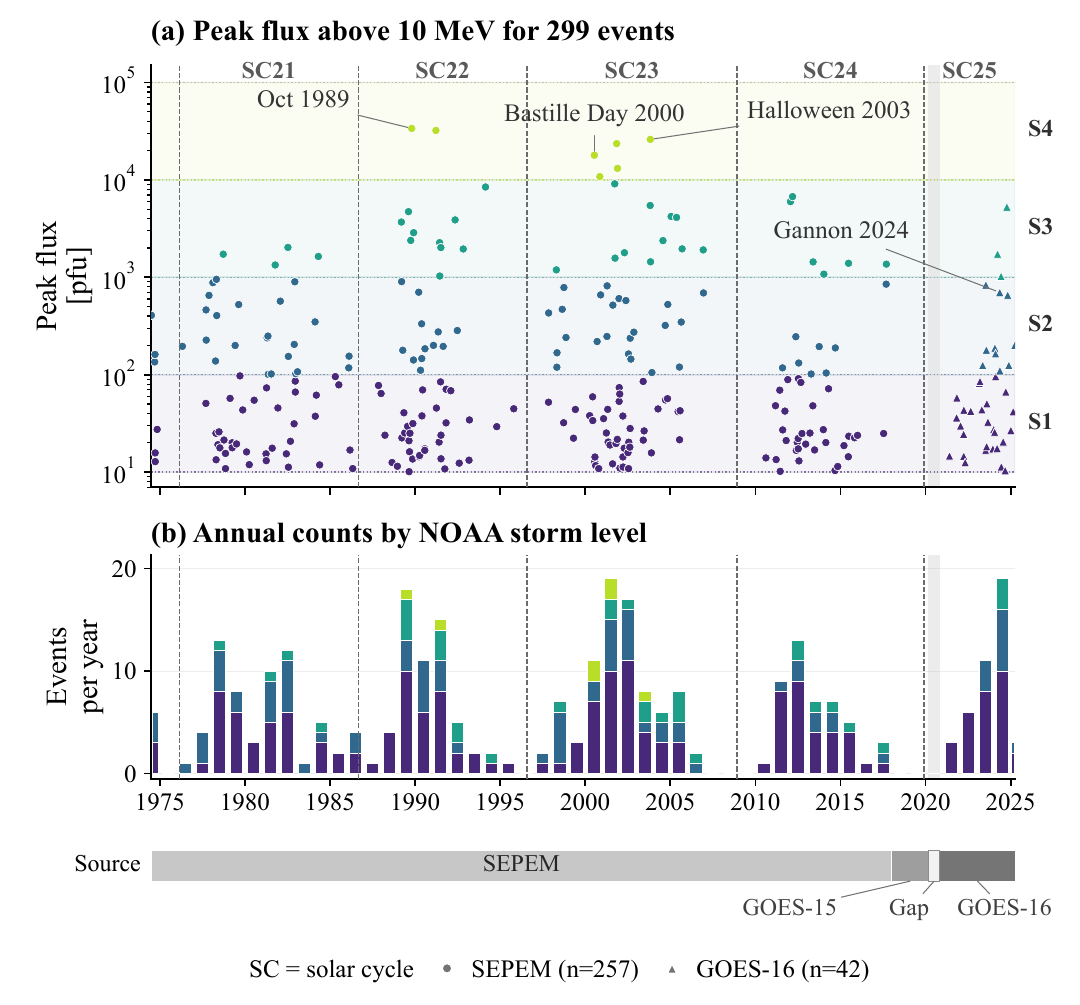}
    \caption{\textbf{Peak proton flux above 10~MeV and annual SEP event counts, July 1974 to April 2025.}}
    \label{fig:full-record}
\end{figure}

The peak proton fluxes and annual counts for all 299 events are shown in Figure~\ref{fig:full-record}.

The event window begins 12 hours before the first 5-minute measurement at or above 10~pfu for protons above 10~MeV and ends 24 hours after the last such measurement. For protons above 5, 10, 30, 50, and 100~MeV, the peak integral flux is the highest flux recorded within this window, while the event fluence is the integral of the flux over time. To calculate the event fluence, we apply the trapezoidal rule to successive measurements 5 minutes apart. If a measurement is missing, we integrate the flux separately before and after the gap and add the contributions from all intervals of valid measurements,

\begin{equation}
    \Phi(>E)=\sum_{k}\int_{t_{k,0}}^{t_{k,1}}J_{>E}(t)\,dt,
    \label{eq:fluence}
\end{equation}

\noindent
where $J_{>E}(t)$ is the integral proton flux above energy $E$, and $t_{k,0}$ and $t_{k,1}$ are the times of the first and last measurements, respectively, in the $k$th interval. Fluence is reported in protons cm$^{-2}$ sr$^{-1}$.

\FloatBarrier

\subsection{Extreme event characterization}
\label{method:sep-hazard}

A 100-year return level is a value expected to be exceeded, on average, once in 100 years. For example, \citeA{lucas_geoelectric_2020} estimated 100-year geoelectric fields by fitting a lognormal distribution to the peak fields from 84 geomagnetic storms. To estimate the 100-year return levels for SEPs from approximately 50 years of observations, we first determine how often the peak flux or fluence exceeds a threshold $u$. For each observation $X$ above the threshold, we then calculate the excess by subtracting $u$ from $X$. For individual events, $u$ is the 90th percentile of peak flux or event fluence, while for annual fluence it is the 60th percentile.

Each of these percentiles is calculated separately for protons above 5, 10, 30, 50, and 100~MeV. While event fluence refers to a single SEP event, several events can contribute to the annual fluence. Since each event window includes 12 hours before the event and 24 hours after it, the windows of successive events may overlap. To calculate annual fluence, we merge overlapping windows before integrating the flux within each calendar year. Thus, a measurement that falls within two event windows contributes to the fluence of each event but only once to the annual fluence. For a window that extends into the next year, we divide the measurements at 00:00~UTC on 1 January and include each part in the corresponding year. Of the complete calendar years from 1975 through 2024, all except 2020 have at least 95\% observational coverage, giving 49 annual observations.

For both peak flux and event fluence, 30 of the 299 events exceed the 90th percentile. For annual fluence, however, only 5 of the 49 observations exceed the same percentile, while 20 exceed the 60th percentile.

To assess the sensitivity of the return levels to this choice, we vary the threshold from the 80th to the 94th percentile for event peak flux and event fluence and from the 55th to the 80th percentile for annual fluence. The sensitivity of the event estimates is shown in Figure~\ref{fig:app-extreme-diagnostics} of~\ref{app:diagnostics}.

We fit a generalized Pareto distribution (GPD) to the excesses $X-u$ by maximum likelihood, using the peaks-over-threshold approach \cite{castillo_fitting_1997}. The mean annual exceedance rate, $\lambda$, is the number of observations above $u$ divided by the effective observation time in years.

\begin{figure}[H]
    \centering
    \includegraphics[width=\textwidth]{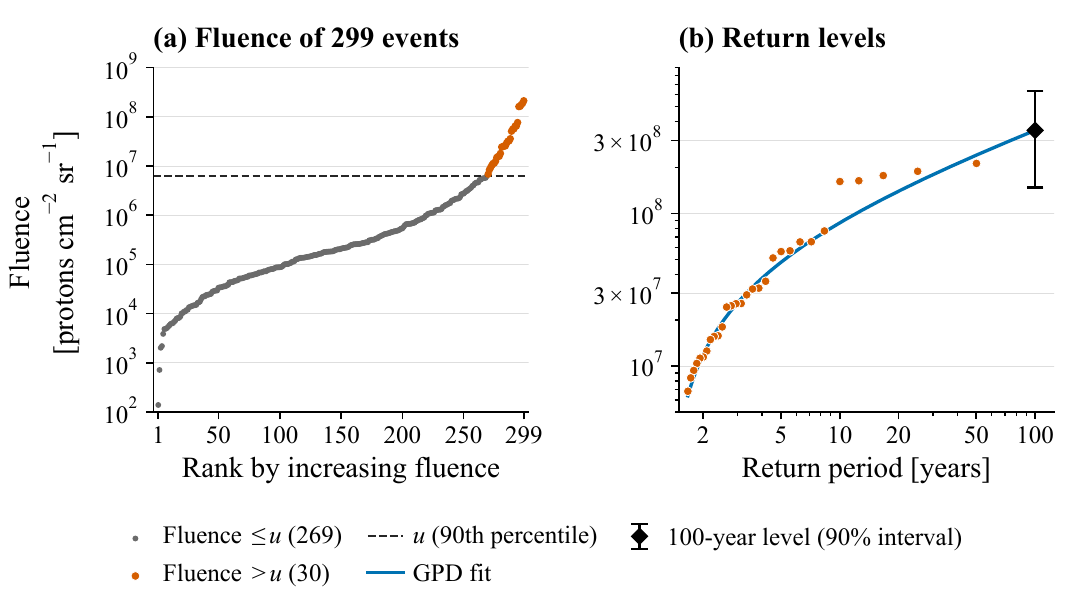}
    \caption{\textbf{Event fluence above 30~MeV and the 100-year return level.}}
    \label{fig:fluence-threshold}
\end{figure}

For example, the 90th percentile of event fluence for protons above 30~MeV is $6.39\times10^{6}$~protons~cm$^{-2}$~sr$^{-1}$, as shown in Figure~\ref{fig:fluence-threshold}a. With 30 exceedances in 50.082 years, $\lambda=30/50.082$, or about 0.60 events per year. Thus, about 60 events per century are expected to exceed $u$. The 100-year return level is the fluence that, on average, one of those 60 events would exceed.

\FloatBarrier

For the observed events in Figure~\ref{fig:fluence-threshold}b, we rank the fluences from largest to smallest and divide the effective observation time by each rank to estimate the return period. The largest observed fluence thus corresponds to an estimated return period of approximately 50 years, while the 100-year return level requires extrapolation. For a return period $T$, the return level $x_T$ is estimated from the fitted GPD as

\begin{equation}
    x_T=u+\frac{\sigma}{\xi}\left[(\lambda T)^{\xi}-1\right],
    \label{eq:return_level}
\end{equation}

\noindent
where $\sigma$ and $\xi$ are the GPD scale and shape parameters, respectively. In the $\xi\to0$ limit, $x_T=u+\sigma\ln(\lambda T)$ is used. We report the 50-, 100-, and 150-year return levels.

Since the frequency and magnitude of SEP events vary from one solar cycle to another, we estimate the uncertainty in the return levels by sampling the observations from each solar cycle together. The observations cover six solar cycles, including the latter part of Solar Cycle 20 and the first part of Solar Cycle 25. Each event is assigned to the solar cycle in which its peak occurs, while each annual fluence is assigned to the cycle that includes 1 July of that year.

For each of the 1,000 bootstrap samples, we select six solar cycles at random, allowing a cycle to be selected more than once. If, for example, a sample includes Solar Cycle 23 twice and omits Solar Cycle 24, both the observations and the observation time for Solar Cycle 23 count twice. Thus, both the number of exceedances and the total observation time can vary among samples.

For each sample, the threshold $u$ remains fixed, while the exceedance rate $\lambda$ and the GPD parameters are estimated again. A fit requires at least 15 exceedances for event peak flux or event fluence and 8 for annual fluence. We exclude a sample from the calculation for that quantity if the fit fails or if any return level is negative, undefined or infinite. For each return period, the 5th and 95th percentiles of the remaining estimates define the 90\% interval.

Two SEP events with the same peak flux and fluence can differ in duration and in the timing of secondary peaks. The time profile of an event describes how the proton flux varies from one measurement to the next. To calculate satellite exposure as geomagnetic conditions change, we need a complete profile at all five energy thresholds.

Since every proton above 30~MeV also has an energy above 10~MeV, the integral flux above 30~MeV cannot exceed that above 10~MeV. The same condition applies to each pair of adjacent energy thresholds. In one of the 257 SEPEM events, the flux above 30~MeV exceeded that above 10~MeV by approximately \mbox{$1.1\times10^{-16}$~pfu} in a single measurement. In 21 of the 42 GOES-16 events, the calibrated flux above 10~MeV exceeded that above 5~MeV at least once, while 5 other events had missing measurements. Excluding these 27 events leaves 272 complete profiles, although all 299 events contribute to the estimates of peak flux and event fluence.

\begin{figure}[H]
    \centering
    \includegraphics[width=\textwidth]{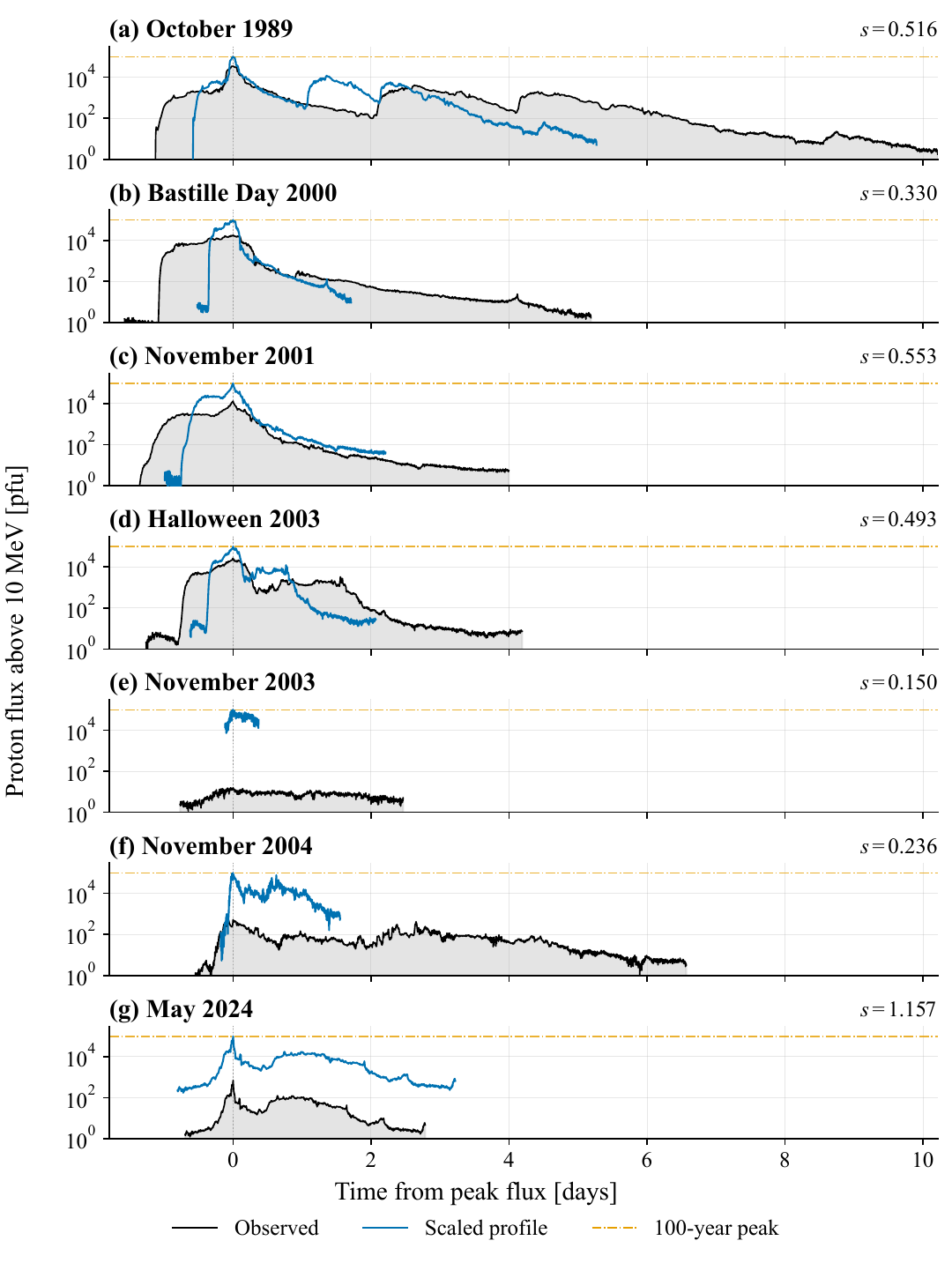}
    \caption{\textbf{Observed and scaled proton fluxes above 10~MeV for seven SEP events.} The duration of each scaled event is $s$ times its observed duration.}
    \label{fig:historical-profiles}
\end{figure}

Figure~\ref{fig:historical-profiles} shows seven of the retained profiles from October 1989, Bastille Day 2000, November 2001, Halloween 2003, November 2003, November 2004, and May 2024. To compare how the flux varies with time, we scale each profile separately to the same 100-year peak flux and event fluence above 10~MeV. For the five-channel scenario used in the transmission calculations, the proton fluxes are scaled from the Bastille Day profile. The geomagnetic conditions are taken from observed storm histories.

To obtain the 100-year peak flux at each energy threshold $E$, we multiply every flux measurement in the profile by the ratio of the 100-year peak to the observed peak, \mbox{$A_E=J_{100,\mathrm{peak}}(>E)/J_{\mathrm{obs,peak}}(>E)$}. However, multiplying the flux by $A_E$ also multiplies the event fluence by $A_E$. To match the 100-year fluence above 10~MeV as well as the peak flux, we therefore adjust the duration of the event by a factor $s$,

\begin{equation}
    s=\frac{\Phi_{100}(>10\,\mathrm{MeV})}
    {A_{10}\Phi_{\mathrm{obs}}(>10\,\mathrm{MeV})},
    \label{eq:duration-scaling}
\end{equation}

\noindent
where $\Phi_{100}$ and $\Phi_{\mathrm{obs}}$ are the estimated 100-year and observed event fluences, respectively. With $t_0$ denoting the observed peak time above 10~MeV, the scaled flux at time $t$ is

\begin{equation}
    J_{100,>E}(t)=A_E J_{\mathrm{obs},>E}\left[t_0+\frac{t-t_0}{s}\right].
    \label{eq:scaling}
\end{equation}

\noindent
For the Bastille Day event, $s=0.330$. Thus, the flux measured 1 hour after the observed peak above 10~MeV is scaled and assigned to a time about 20 minutes after the peak. The same change in duration applies at all five energy thresholds. However, since $s$ is calculated from the fluence above 10~MeV, the fluences above 5, 30, 50, and 100~MeV need not equal their respective 100-year estimates.

Scaling each peak separately can change the order of the integral fluxes. After linear interpolation at 1-minute intervals, we therefore compare the fluxes at adjacent energy thresholds at each minute, starting at 100~MeV and proceeding toward 5~MeV. For example, if the scaled flux above 5~MeV is smaller than that above 10~MeV, we increase the flux above 5~MeV to equal that above 10~MeV.

\subsection{Satellite states and geomagnetic access}
\label{method:cutoff}

The satellite population consists of 13,454 satellites registered in several countries. Orbital data include two-line element sets (TLEs) from Space-Track \cite{space_track_2026} and orbital parameters from the General Catalog of Artificial Space Objects \cite{mcdowell_general_2020}. For the 13,123 satellites with TLEs, we calculate positions and velocities in the True Equator, Mean Equinox (TEME) frame using the Simplified General Perturbations 4 (SGP4) model \cite{vallado_revisiting_2006}.

For the remaining 331 satellites, the catalog gives the perigee, apogee, and inclination. To reconstruct each orbit, we also need to know where the satellite crosses the equator from south to north, where it reaches perigee, and where it is along the orbit at the reference time. These quantities are specified by the right ascension of the ascending node, the argument of perigee, and the mean anomaly, respectively.

For each satellite, we draw the three angles once from uniform distributions over $[0^\circ,360^\circ)$. Starting from the orbit specified by these angles and the catalog values, we calculate the position and velocity at each time by numerical integration with the $J_2$ perturbation retained \cite{montenbruck_satellite_2000}. Each reconstructed orbit therefore represents one possible orientation and phase.

Since the most recent TLEs give the orbital elements for different dates and times, we propagate all satellite orbits to a common reference time of 04:30~Coordinated Universal Time (UTC) on 13 January 2026, the median TLE epoch rounded to the nearest 5 minutes. For the fleet calculation with the scaled Bastille Day profile, we align the proton flux peak above 10~MeV at 12:30~UTC on 15 July 2000 with the reference time of 04:30~UTC on 13 January 2026. The Dst index reached its minimum at 00:00~UTC on 16 July 2000, 11.5 hours after the proton peak. To preserve this time difference, we apply the geomagnetic conditions at the Dst minimum to the satellite positions at 16:00~UTC on 13 January 2026, 11.5 hours after the reference time.

The positions and velocities calculated with SGP4 are in TEME, while those obtained by numerical integration are in the Geocentric Celestial Reference System. Both are transformed to the International Terrestrial Reference System to calculate latitude, longitude, and altitude relative to the World Geodetic System 1984 (WGS84) ellipsoid. At the reference time, the calculation yields all three position components and all three velocity components for 13,449 satellites within the altitude range of 100 to 500,000~km.

Solar wind and interplanetary magnetic field measurements are obtained from the National Aeronautics and Space Administration (NASA) five-minute OMNI and hourly OMNI2 data sets \cite{king_solar_2005,nasa_omniweb}, and the Dst index from the World Data Center for Geomagnetism, Kyoto \cite{kyoto_dst}. We use the Tsyganenko 2001 (T01) model for the external magnetic field \cite{tsyganenko_model_2002_part2}. Its inputs are the interplanetary magnetic field components $B_y$ and $B_z$ in geocentric solar magnetospheric coordinates, solar wind dynamic pressure $P_{\mathrm{dyn}}$, Dst, and the history terms $G_1$ and $G_2$. For the direct event calculations, we replace missing five-minute measurements with OMNI2 measurements from the same hour, where available. We calculate $G_1$ and $G_2$ from 12 consecutive five-minute samples of solar wind speed, $B_y$, and $B_z$. These history terms represent forcing over the preceding hour and are recalculated at five-minute intervals. The hourly Dst value labeled at hour $h$ is applied from $h$ to $h+1$. For comparison, we also use the Tsyganenko and Sitnov 2005 (TS05) model \cite{tsyganenko_modeling_2005}. Table~\ref{tab:calculations} summarizes the cadence, rigidity increment, and handling of unavailable T01 inputs for each calculation. Cutoff rigidity is calculated only at times for which all six T01 inputs are available.

\begin{table}[H]
\centering
\caption{\textbf{Configuration of the cutoff rigidity calculations.} T01 is used throughout, with the stated TS05 comparison. Hourly replacement uses an available OMNI2 measurement from the same hour to replace a missing five-minute measurement. Interpolation connects valid observations.}
\label{tab:calculations}
\vspace{2mm}
\footnotesize
\setlength{\tabcolsep}{2.2pt}
\renewcommand{\arraystretch}{0.95}
\begin{tabular*}{0.99\linewidth}{@{}p{0.22\linewidth}@{\extracolsep{\fill}}p{0.27\linewidth}p{0.12\linewidth}p{0.09\linewidth}p{0.21\linewidth}@{}}
\hline
\textbf{Calculation} & \textbf{Events} & \textbf{Cadence} & $\boldsymbol{\Delta R}$ \textbf{(GV)} & \textbf{T01 input treatment} \\
\hline
Fleet access at five storm phases & Bastille Day 2000 & Phase epochs & 0.100 & Hourly replacement and interpolation \\
Fleet timing comparison, 191 satellites & Bastille Day 2000 & 15 min & 0.100 & Hourly replacement and interpolation \\
Scaled profile timing, 48 configurations & Bastille Day 2000 & 15 min & 0.020 & Hourly replacement and interpolation \\
T01 and TS05 at geosynchronous altitude & Bastille Day 2000 & Three times & 0.100 & Hourly replacement and interpolation \\
Direct event histories, 48 configurations & Bastille Day 2000, November 2001, September 2017, and May 2024 & 5 min & 0.020 & Hourly replacement \\
Wider storm analysis & Bastille Day 2000, 5 October 2000, Halloween 2003, 8 May 2005, and May 2024 & 15 min, with a 5 min sensitivity check & 0.020 & Time excluded when inputs are incomplete \\
Observed cutoff boundary comparisons & Bastille Day 2000 and May 2024 & Pass geometry & 0.020 & Hourly replacement \\
Global cutoff map comparison & May 2024 & Two epochs & 0.020 & Complete at both epochs \\
\hline
\end{tabular*}
\end{table}

Geomagnetic cutoff rigidity is calculated with the Oulu Open-source geomagneToSphere prOpagation tool (OTSO) \cite{larsen_otso_2023}, which traces vertically incident protons backward through the International Geomagnetic Reference Field and the selected external model \cite{alken_international_2021,tsyganenko_model_2002_part2}. A trajectory is classified as allowed when it escapes the modeled field and forbidden when it returns toward Earth. Rigidity is scanned from 20.000 to 0.000~GV, and three values are obtained. Below the lower cutoff $R_{\mathrm{l}}$, all trajectories are forbidden. Above the upper cutoff $R_{\mathrm{u}}$, all are allowed. Between them, allowed and forbidden trajectories alternate in the penumbra, and the effective cutoff $R_{\mathrm{c}}$ reduces this region to a single value with the same total allowed width. A result with $R_{\mathrm{u}}=20.000$~GV reaches the scan boundary and is treated as censored.

A 30~MeV proton has a rigidity of 0.239~GV. A position is classified as accessible to 30~MeV protons when $R_{\mathrm{u}}<0.239$~GV and blocked when $R_{\mathrm{l}}>0.239$~GV. When $R_{\mathrm{l}}\leq0.239~\mathrm{GV}\leq R_{\mathrm{u}}$, the particle rigidity lies within the penumbra and the access state is classified as undetermined.

To assess the sensitivity of proton access to the choice of external magnetic field model, we repeat the OTSO calculations using TS05 and compare the effective cutoff rigidities with those obtained using T01. In addition to the solar wind and geomagnetic measurements, TS05 requires six variables, $W_1$ through $W_6$, which account for the preceding solar wind conditions and are obtained from the Qin--Denton database \cite{qin_solar_2007}. At the pressure maximum and Dst minimum, all six variables have a Qin--Denton status of 0.

Using the geomagnetic conditions observed during the Bastille Day storm, we calculate the effective cutoff rigidity across the geographic equatorial plane at three stages of the event, corresponding to the peak proton flux above 10~MeV, maximum solar wind dynamic pressure and minimum Dst. In the first comparison, the proton peak coincides with the reference time of 04:30~UTC on 13 January 2026. In the other two comparisons, however, we assign the Dst minimum to this reference time, so the pressure maximum occurs 9~h earlier, at 19:30~UTC on 12 January 2026. At each stage, we use the same time and equatorial coordinates for T01 and TS05 and calculate the magnetopause using the model of \citeA{shue_magnetopause_1998}. We use WGS84 positions with the axis of the magnetopause aligned with the aberrated solar wind direction and repeat the calculation with the axis aligned with the direction of the Sun to assess the sensitivity to this choice.

Furthermore, to examine how geomagnetic shielding varies with longitude at geosynchronous altitude, we select 12 positions separated by $30^\circ$ along an equatorial geosynchronous orbit (GEO) at an altitude of 35,786~km. Since a 30~MeV proton has a rigidity of 0.239~GV, we determine how many of the 12 positions have an effective cutoff rigidity exceeding 0.239~GV at each stage of the storm. Positions outside the modeled magnetopause are excluded from this comparison, while in the transmission calculation we report them separately and assign them full access.

We compare the calculated cutoffs with measurements from the Solar, Anomalous, and Magnetospheric Particle Explorer (SAMPEX) during the Bastille Day event and from the Medium Energy Proton and Electron Detector (MEPED) instruments during the May 2024 Gannon storm. During a polar pass, a satellite may cross the cutoff boundary twice, once as it approaches the pole and again as it moves away. In each direction, we locate the crossing at the point along the satellite's orbit where the smoothed proton flux equals half the mean flux measured over the polar region. The extraction rules and smoothing sensitivity are detailed in~\ref{app:extraction}. We compare the observed and calculated positions of the boundary in absolute solar magnetic latitude and report the two sets of measurements separately because the instruments differ in energy range and angular response.

For SAMPEX, we use the first differential energy channel of the Proton/Electron Telescope (PET), which covers 27.4 to 37.4~MeV, corresponding to rigidities of 0.228 to 0.268~GV \cite{leske_observations_2001,sampex_data_center_2026}. Using the satellite positions from the SAMPEX orbit files, we calculate the vertical cutoff rigidity along each pass with OTSO and T01. Proceeding from the pole toward the equator, we locate the modeled boundary for 30~MeV protons by interpolating between the last position where the effective cutoff is at or below 0.239~GV and the first where it exceeds 0.239~GV.

We define the storm phases relative to the sudden storm commencement at 14:35~UTC on 15 July 2000 and the Dst minimum at 00:00~UTC on 16 July 2000. Of the 129 crossings identified in 5 days of SAMPEX measurements, 125 fall within the selected storm phases and have the required T01 inputs. For 120 of these, we can locate the corresponding modeled boundary.

For the Gannon storm, we use calibrated MEPED P1 measurements at 2-second intervals from the Meteorological Operational (MetOp) satellites B and C and the Polar Operational Environmental Satellites (POES) NOAA-15, NOAA-18, and NOAA-19 \cite{yando_meped_2011,noaa_poes_metop_sem_2026}. The nominal energy of the omnidirectional channel is 25~MeV, corresponding to a rigidity of 0.218~GV. Of the 704 observed crossings, 396 have complete T01 inputs, and the corresponding modeled boundary can be located for 394 using the effective cutoff rigidity.

The signed difference is defined as $\Delta\lvert\Lambda\rvert=\lvert\Lambda_{\mathrm{OTSO}}\rvert-\lvert\Lambda_{\mathrm{obs}}\rvert$, which is positive when the modeled vertical cutoff lies poleward of the instrument boundary. For each instrument, we group the crossings by storm phase and by 6-hour intervals of magnetic local time and calculate the median latitude difference in each group.

For the global comparison, we use maps of vertical cutoff rigidity from the Nowcast of Aerospace Ionizing Radiation System (NAIRAS) \cite{mertens_nairas_2023,kress_solar_2010}. The $5^\circ\times5^\circ$ grid consists of 35 latitudes from $85^\circ$S to $85^\circ$N and 72 longitudes from $0^\circ$ to $355^\circ$. At each of the 2,520 locations, we compare the NAIRAS and OTSO cutoffs at 1.003~$R_E$ under quiet conditions on 9 May 2024 at 14:00~UTC and during the main phase of the Gannon storm on 11 May 2024 at 04:00~UTC. For each location, we calculate the difference $\Delta R_{\mathrm{c}}=R_{\mathrm{c}}^{\mathrm{NAIRAS}}-R_{\mathrm{c}}^{\mathrm{OTSO}}$ and the change from quiet to storm conditions in each model.

Since meridians converge toward the poles, a grid cell at high latitude covers a smaller area than a cell of the same angular dimensions at the equator. We therefore weight each location by the cosine of its geocentric latitude when calculating the global statistics.

For the Bastille Day event, we calculate cutoff rigidity for up to 13,448 satellites during five storm phases corresponding to quiet conditions, shock arrival, strongly southward $B_z$, minimum Dst, and recovery. To resolve changes between these times, we also calculate cutoff rigidity at 15-minute intervals for 191 satellites selected by semi-major axis, eccentricity, inclination, and geosynchronous longitude. This group includes 79 satellites in LEO, 40 in medium Earth orbit (MEO), 40 in GEO, and 32 in highly elliptical orbit (HEO). The LEO, MEO, and GEO samples are shown in Appendix Figure~\ref{fig:app-satellite-sampling}a.

To examine how geomagnetic access varies with magnetic local time, orbit, and storm conditions, we repeat the calculations for the Bastille Day 2000, November 2001, September 2017, and May 2024 Gannon events. In this comparison, we assign the start of each SEP event to 04:30~UTC on 13 January 2026. Thus, the satellites occupy the same positions at the onset of each event, while the time from onset to peak flux varies among events.

We select 3 orbits in each of the four orbital regimes (LEO, MEO, GEO, and HEO). For each of the 12 orbits, we calculate 4 starting positions by adding $0^\circ$, $90^\circ$, $180^\circ$, and $270^\circ$ to the mean anomaly at the reference time. This gives 12 configurations in each orbital regime and 48 in total.

At 5-minute intervals, we calculate the cutoff rigidity for each configuration. To estimate the fraction of positions accessible to 30~MeV protons in each orbital regime, we divide the number of positions that these protons can reach by 12. Thus, each configuration has a weight of $1/12$ within its orbital regime.

The calculations for each event use the proton flux and geomagnetic conditions observed during that event. We use the complete profiles for Bastille Day and Gannon, while for November 2001 and September 2017 we use the continuous interval around each proton peak for which all T01 inputs are available.

When the geomagnetic cutoff energy is at or below the selected energy $E$, the full incident flux above $E$ contributes to the transmitted flux. However, when the cutoff energy exceeds $E$, only the flux above the cutoff energy contributes. For incident integral flux $J_{>E}(t)$ and cutoff rigidity $R$, the instantaneous transmitted fraction is defined as

\begin{equation}
    \tau_{>E}(t,R)=
    \frac{J_{>\max[E,E(R)]}(t)}
    {J_{>E}(t)},
    \label{eq:instantaneous-transmission}
\end{equation}

\noindent
where $E(R)$ is the proton kinetic energy corresponding to cutoff rigidity $R$. Between the 5, 10, 30, 50, and 100~MeV thresholds the spectrum is interpolated as a piecewise power law in energy. Above 100~MeV it is extended with the slope from 50 to 100~MeV and the result is reported as extrapolated. For a time-varying cutoff $R(t)$, the ratio of transmitted to incident fluence is calculated as

\begin{equation}
    \mathcal{T}_{>E}=
    \frac{\displaystyle\int_{\mathcal{S}}
    J_{>\max[E,E(R(t))]}(t)\,dt}
    {\displaystyle\int_{\mathcal{S}}J_{>E}(t)\,dt},
    \label{eq:transmission}
\end{equation}

\noindent
where $\mathcal{S}$ includes only the times for which both the incident proton flux and the cutoff rigidity are available. In the fleet timing comparison, for example, we calculate cutoff rigidity every 15 minutes and proton flux every minute. For each 1-minute flux value, we use the cutoff calculated at the start of the corresponding 15-minute interval. If the cutoff is missing for an interval, we omit that interval from both integrals. For each of the four observed events, we integrate over consecutive 5-minute samples using the trapezoidal rule. To compare exposure by magnetic local time, we group the samples into eight 3-hour intervals. For each pair of consecutive measurements, we multiply each flux by 150~s, half the time between measurements, and add the result to the corresponding local time interval. We then divide the accumulated transmitted fluence by the incident fluence for the same positions and times. The calculation with $R_{\mathrm{c}}$ gives the nominal transmitted fluence. The calculations with $R_{\mathrm{l}}$ and $R_{\mathrm{u}}$ give the permissive and restrictive estimates, and their difference expresses the penumbral range. In the four direct event calculations, every position outside the magnetopause coincides with a Shue input beyond the fitted range of the model, and this contribution is reported as magnetopause extrapolation.

To illustrate the effect of the cutoff at a single energy, we multiply the incident flux above 30~MeV at each time by the fraction of configurations accessible to 30~MeV protons. We use $R_{\mathrm{c}}$ for the central curves and $R_{\mathrm{l}}$ and $R_{\mathrm{u}}$ for the ranges. We assign full proton access to positions outside the modeled magnetopause. The fluence ratios calculated with Equation~\ref{eq:transmission} also include higher energy protons that can reach a position when 30~MeV protons are blocked.

For the 191 satellites, we compare proton access during the Bastille Day event with access when we shift the storm so that the Dst minimum coincides with the proton peak, as detailed in Appendix Figure~\ref{fig:app-satellite-sampling}b. For the 48 orbital configurations, we instead delay the scaled proton profile by 8~h relative to the same storm. The proton flux above 10~MeV then peaks at 20:30~UTC on 15 July 2000, when $B_z=-47.99$~nT. The minimum value of $B_z$ was $-58.78$~nT at 19:55~UTC, 35~min earlier. We keep the satellite trajectories and T01 cutoffs unchanged and sum the transmitted and incident fluxes at 1-minute intervals over the 12 configurations in each orbital regime. Both fluxes are available for 3,210 minutes with the original timing and 3,191 minutes after the delay. When we restrict both calculations to the same 3,191 minutes, all percentages remain unchanged to one decimal place.

\section{Results}
\label{sec:results}

\subsection{Extreme solar proton flux and fluence}
\label{results:return-levels}

The SEPEM and GOES-16 data sets account for 257 and 42 SEP events, respectively, over approximately 50 years of observations. By fitting a GPD to the excesses above the 90th percentile of event peak flux, we find that the 100-year peak flux above 10~MeV is $9.71\times10^4$~pfu, with a 90\% bootstrap interval from $3.43\times10^4$ to $1.85\times10^5$~pfu, as indicated in Figure~\ref{fig:extreme-values-peak}b. This estimate is approximately 2.9 times the largest peak flux in our catalog, $3.38\times10^4$~pfu, recorded on 20 October 1989.

\begingroup
\setlength{\intextsep}{5pt}
\begin{figure}[H]
    \centering
    \includegraphics[width=\textwidth]{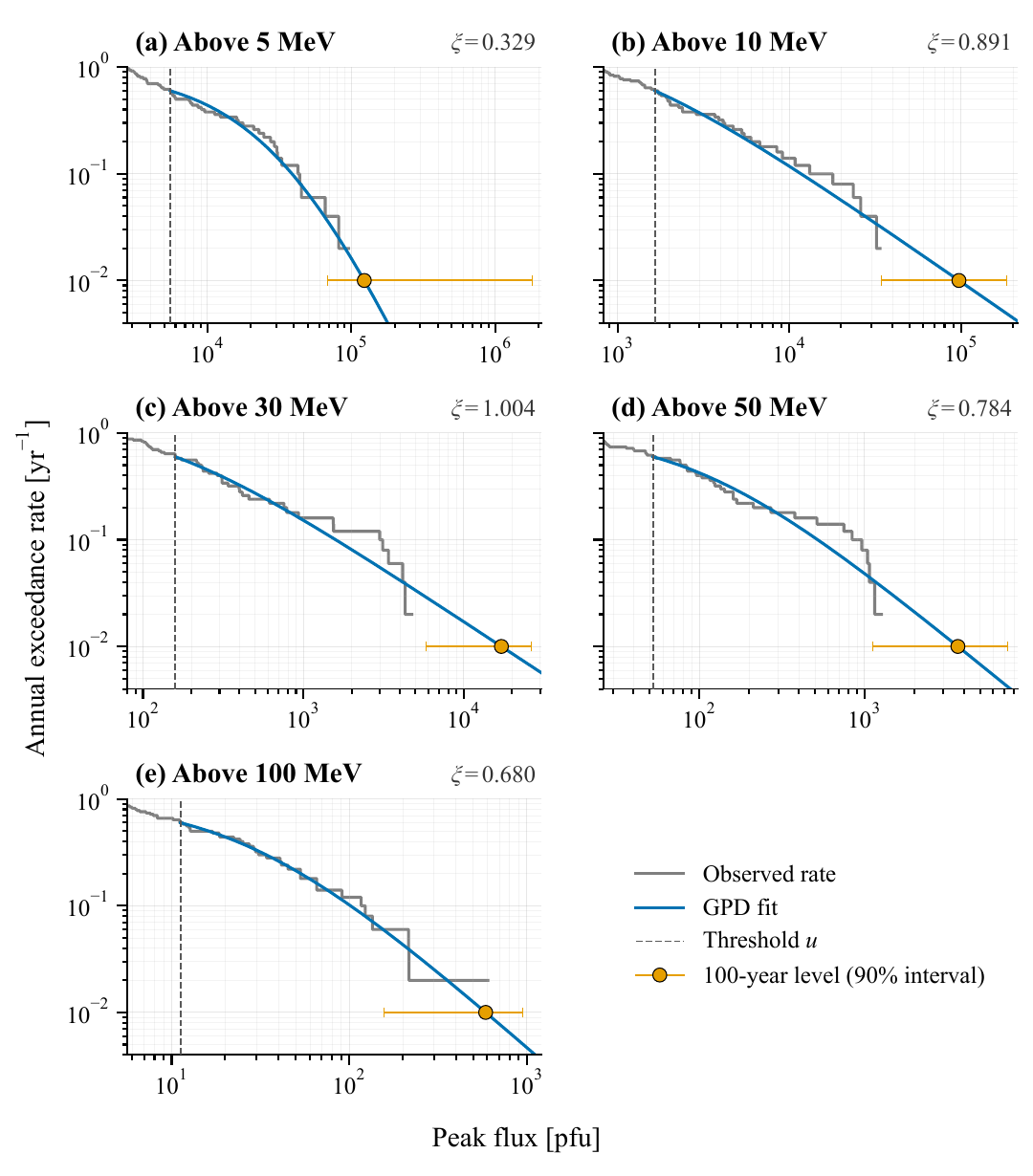}
    \caption{\textbf{Annual exceedance rates for peak proton flux.}}
    \label{fig:extreme-values-peak}
\end{figure}
\endgroup

Similarly, for protons above 10 and 30~MeV, we estimate 100-year event fluences of $1.83\times10^9$ and $3.50\times10^8$~protons~cm$^{-2}$~sr$^{-1}$, respectively, as indicated in Figures~\ref{fig:extreme-values-fluence}b and~\ref{fig:extreme-values-fluence}c. For isotropic arrival, the estimate above 30~MeV corresponds to an omnidirectional fluence of $4.39\times10^9$~protons~cm$^{-2}$, with a 90\% bootstrap interval from $1.86\times10^9$ to $7.96\times10^9$~protons~cm$^{-2}$.

\begingroup
\setlength{\intextsep}{5pt}
\begin{figure}[H]
    \centering
    \includegraphics[width=\textwidth]{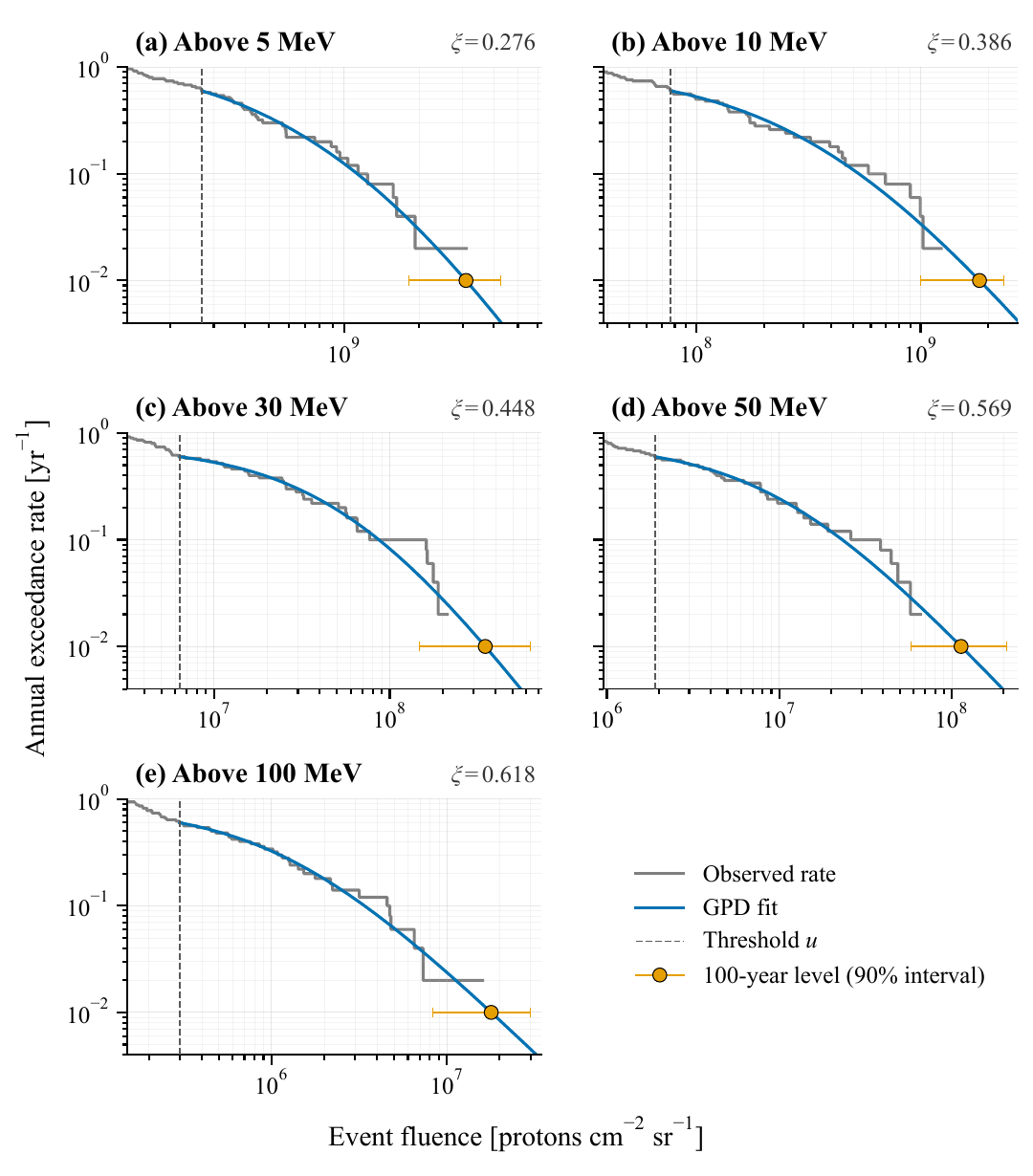}
    \caption{\textbf{Annual exceedance rates for event fluence.}}
    \label{fig:extreme-values-fluence}
\end{figure}
\endgroup

\begin{samepage}
Likewise, when we include all SEP events in each calendar year, we find that the 100-year annual fluence above 30~MeV is $8.04\times10^8$~protons~cm$^{-2}$~sr$^{-1}$, approximately 2.3 times the 100-year fluence for a single event. The 90\% bootstrap intervals for both estimates are given in Appendix Table~\ref{tab:sapphire_comparison}.

\end{samepage}

The fitted GPD shape parameter $\xi$ is positive for both peak flux and event fluence at the five energy thresholds of 5, 10, 30, 50, and 100~MeV. Above 30~MeV, $\xi$ is larger for peak flux than for event fluence, as indicated in Figures~\ref{fig:extreme-values-peak}c and~\ref{fig:extreme-values-fluence}c. Furthermore, to assess the sensitivity of the 100-year estimates to our choice of the 90th percentile, we vary the threshold for fitting the GPD from the 80th to the 94th percentile separately for peak flux and event fluence, as shown in Appendix Figure~\ref{fig:app-extreme-diagnostics}.

\subsection{Sensitivity to the temporal distribution of proton flux}
\label{results:historical-profiles}

For the seven events in Figure~\ref{fig:historical-profiles}, we first scale the proton flux above 10~MeV to the same 100-year peak flux. However, the event fluence, or the area under the flux curve, also depends on how long the flux remains elevated. If we retain the observed durations, the fluence for the Bastille Day event in July 2000 is about 3 times the 100-year estimate, while that for the Gannon storm in May 2024 is about 86\% of the estimate. To obtain the same 100-year fluence without changing the scaled peak flux, we therefore shorten the Bastille Day profile to about one third of its observed duration and lengthen the Gannon profile by about 16\%. Even when the main peaks coincide, differences in duration and in the timing of secondary peaks can affect how much of the fluence arrives during storm recovery.

\subsection{Geomagnetic cutoff rigidity and comparison with observations}
\label{results:field-models}

\begin{figure}[H]
    \centering
    \includegraphics[width=\textwidth]{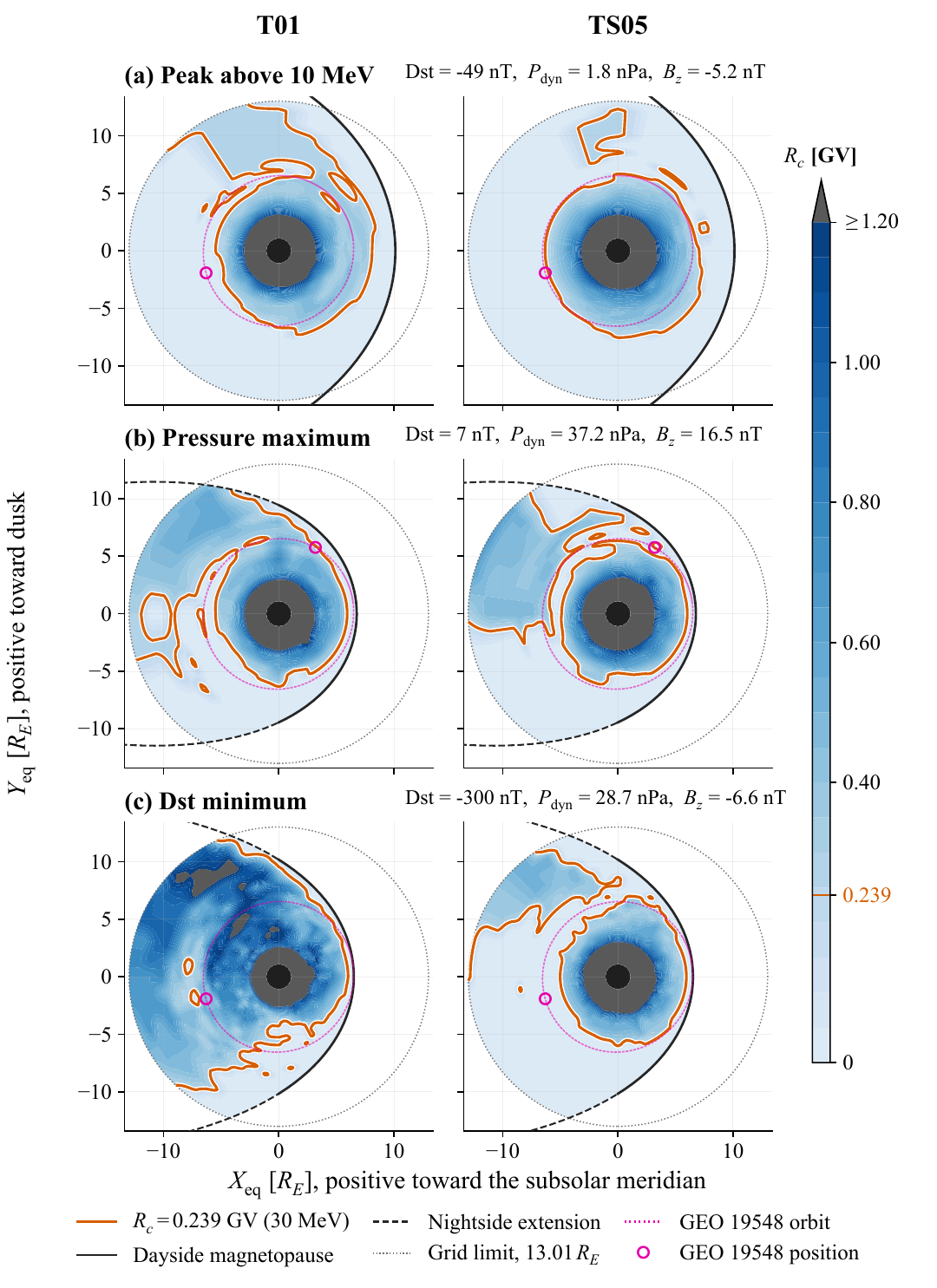}
    \caption{\textbf{Effective cutoff rigidity in the geographic equatorial plane during the Bastille Day event.} Cutoff rigidities are shown only inside the Shue magnetopause.}
    \label{fig:field-models}
\end{figure}

During the Bastille Day event, the proton flux above 10~MeV reaches its maximum at 12:30~UTC on 15 July 2000. At this time, we find that the effective cutoff rigidity exceeds 0.239~GV at 6 and 7 of the 12 geosynchronous longitudes using T01 and TS05, respectively, as indicated in Figure~\ref{fig:field-models}a.

Approximately 2.5~h later, the solar wind dynamic pressure reaches its maximum of 37.2~nPa. Under these conditions, the effective cutoff rigidity exceeds 0.239~GV at only 2 of the 12 longitudes using T01, compared with 6 using TS05, as indicated in Figure~\ref{fig:field-models}b.

However, the largest difference between the two magnetic field models occurs on the nightside of Earth when Dst reaches its minimum of $-300$~nT at 00:00~UTC on 16 July 2000, approximately 11.5~h after the peak proton flux. At this time, one of the 12 positions lies outside the modeled magnetopause. While the effective cutoff rigidity exceeds 0.239~GV at 7 of the remaining 11 longitudes using T01, it exceeds this value at only one longitude using TS05, as indicated in Figure~\ref{fig:field-models}c.

\label{results:observed-cutoffs}
In LEO, the calculated cutoff for vertically incident protons generally lies closer to the pole than the boundary inferred from the satellite measurements. The median difference is $5.4^\circ$ for the 120 SAMPEX crossings during the Bastille Day event and $7.1^\circ$ for the 394 MEPED crossings during the Gannon storm. The differences vary with storm phase and magnetic local time, as detailed in Appendix Figure~\ref{fig:app-observation-otso-validation} and Table~\ref{tab:observation_otso_validation}.

\label{results:nairas}
For 30~MeV protons, NAIRAS and OTSO agree on proton access over 96.1\% of the area compared under quiet conditions and 92.3\% during the main phase of the Gannon storm. We exclude locations where access is uncertain in OTSO. However, between these two times the mean cutoff rigidity decreases by 0.81~GV in OTSO and 0.35~GV in NAIRAS, as detailed in Appendix Figure~\ref{fig:app-nairas-otso-comparison} and Table~\ref{tab:nairas_otso_comparison}.

\subsection{Proton exposure by orbital regime and magnetic local time}
\label{results:event-response}

We use the full Bastille Day and Gannon events, while gaps in the T01 inputs limit the November 2001 and September 2017 calculations to the intervals around the proton peaks. For the Bastille Day and Gannon events, 33\% and 73\% of the incident fluence above 30~MeV, respectively, arrives when at least one input to the magnetopause model lies outside the range used to fit it, as detailed in Appendix Table~\ref{tab:direct-storm-support}.

\begin{figure}[H]
    \centering
    \includegraphics[width=\textwidth]{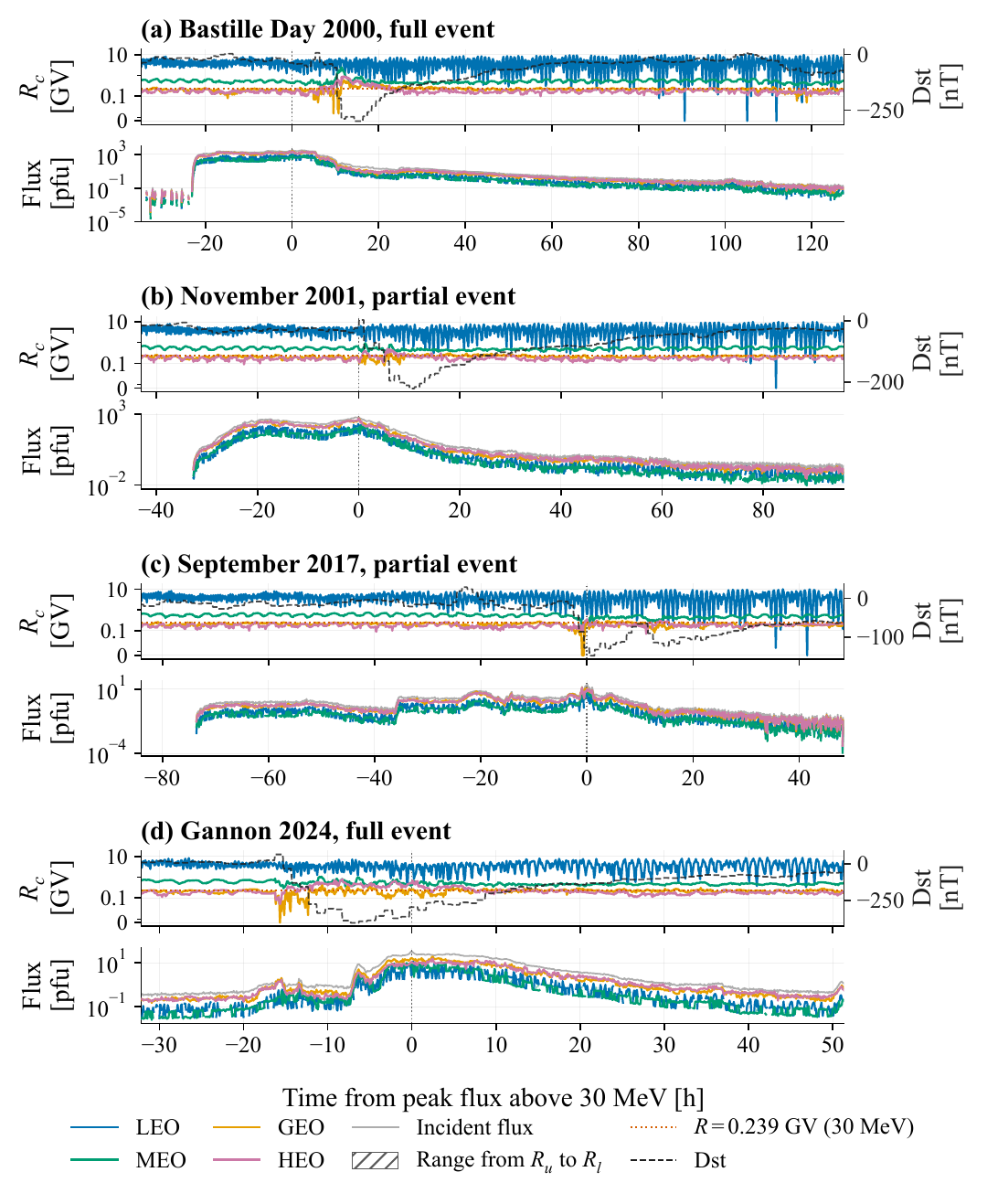}
    \caption{\textbf{Median cutoff rigidity and proton flux above 30~MeV by orbit.} For each orbital regime, the curves in the lower panels give the incident flux above 30~MeV multiplied by the fraction of positions accessible at 30~MeV.}
    \label{fig:event-response}
\end{figure}

During the Bastille Day event in July 2000, the proton flux above 30~MeV peaks approximately 9.6~h before the median cutoff rigidity in GEO first reaches its minimum, as shown in Figure~\ref{fig:event-response}a. During the Gannon storm in May 2024, however, the proton flux peaks approximately 15.7~h after the minimum in GEO, as shown in Figure~\ref{fig:event-response}d. In both storms and in the portions of the November 2001 and September 2017 events shown in Figures~\ref{fig:event-response}b and~\ref{fig:event-response}c, the peak flux and the lowest median cutoff rigidity occur at different times in each of the four orbital regimes.

\label{results:access}
Across the four events, 30~MeV protons can reach 15--16\% of the sampled positions in LEO and 47--56\% in GEO. These percentages count each position once, whereas the fluence depends on the proton flux at the time of access and includes higher energy protons, as detailed in Appendix Table~\ref{tab:direct-storm-transmission}.

During the Bastille Day event, the fraction of incident fluence above 30~MeV transmitted to GEO is 98\% between 00 and 03 magnetic local time compared with 56\% between 09 and 12, as shown in Figure~\ref{fig:direct-access}. Over the full event, 79\% of the incident fluence reaches the sampled GEO orbits compared with 18\% in LEO when we use the effective cutoff rigidity.

\begingroup
\setlength{\intextsep}{3pt}
\enlargethispage{\baselineskip}
\begin{figure}[H]
    \centering
    \includegraphics[width=\textwidth]{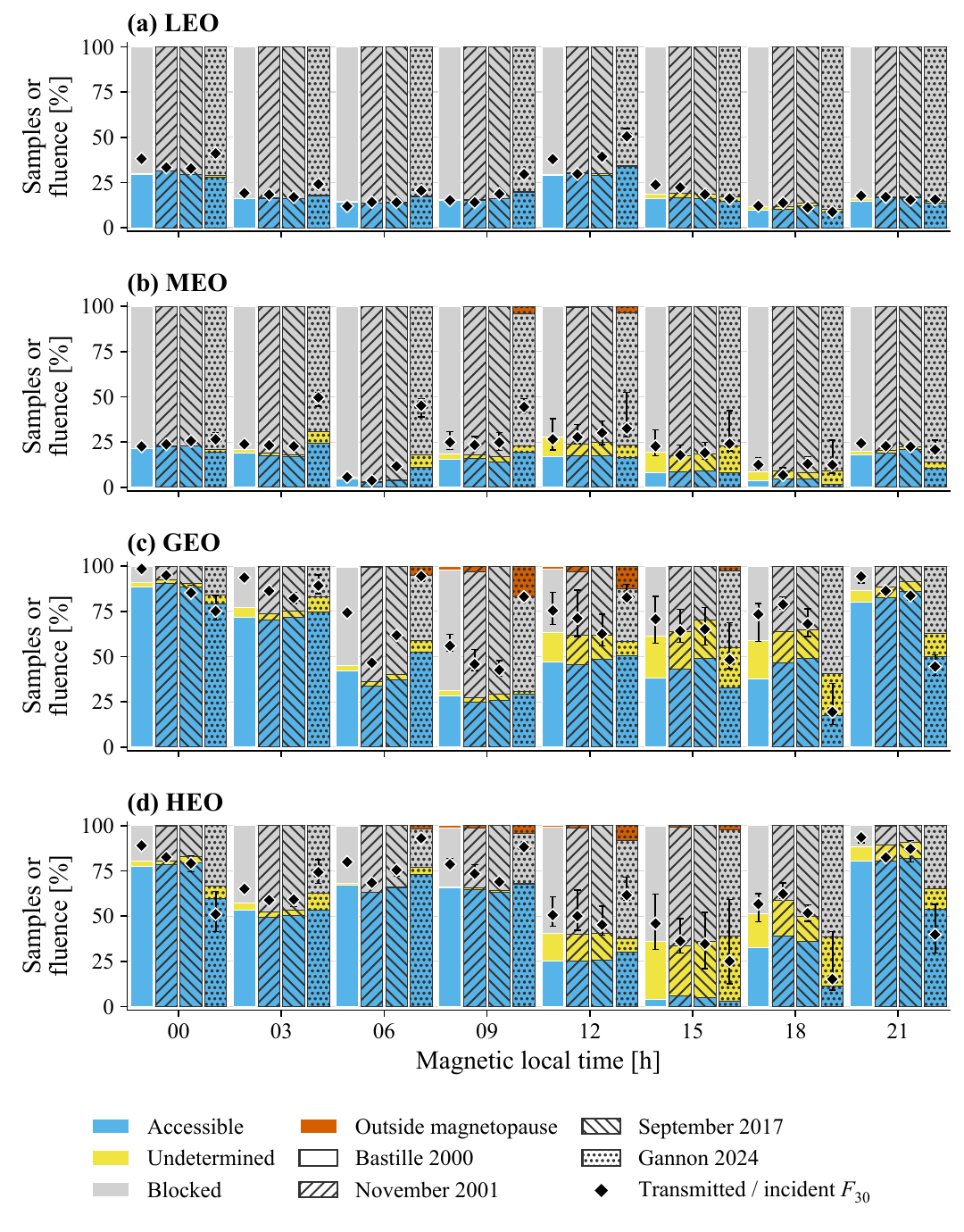}
    \caption{\textbf{Proton access at 30~MeV and fluence transmission above 30~MeV by orbit and magnetic local time.} At every position outside the magnetopause, at least one input to the Shue model lies outside its fitted range.}
    \label{fig:direct-access}
\end{figure}
\endgroup

\subsection{Sensitivity of proton exposure to storm timing}
\label{results:timing}

With an 8~h delay in the scaled Bastille Day profile, the fraction of the fluence above 30~MeV transmitted to LEO, GEO, and HEO decreases, while the fraction transmitted to MEO increases.

With the effective cutoff rigidity, the transmitted fraction decreases from 78.8\% to 67.4\% in GEO, while it increases from 20.5\% to 24.1\% in MEO. Although the ranges for the two timings overlap in both orbits, the direction of change within each orbit is the same for all three cutoff rigidities, as shown in Table~\ref{tab:timing}.

\begin{table}[H]
    \centering
    \caption{\textbf{Percentage of incident fluence above 30~MeV transmitted during the Bastille Day storm for two timings of the scaled proton profile.} The first value uses the effective cutoff rigidity. The values in parentheses use the upper and lower cutoff rigidities, respectively.}
    \label{tab:timing}
    \vspace{2mm}
    \begin{tabular*}{0.96\linewidth}{@{}l@{\extracolsep{\fill}}cc@{}}
    \hline
    \textbf{Orbit} & \textbf{Original timing} & \textbf{Peak delayed by 8~h} \\
    \hline
    LEO & 19.4 (18.6--19.9) & 16.0 (14.6--17.8) \\
    MEO & 20.5 (17.7--24.9) & 24.1 (20.7--35.2) \\
    GEO & 78.8 (73.3--83.9) & 67.4 (63.0--74.5) \\
    HEO & 74.3 (70.0--78.3) & 59.7 (53.4--67.2) \\
    \hline
    \end{tabular*}
\end{table}

\begin{figure}[H]
    \centering
    \includegraphics[width=\textwidth]{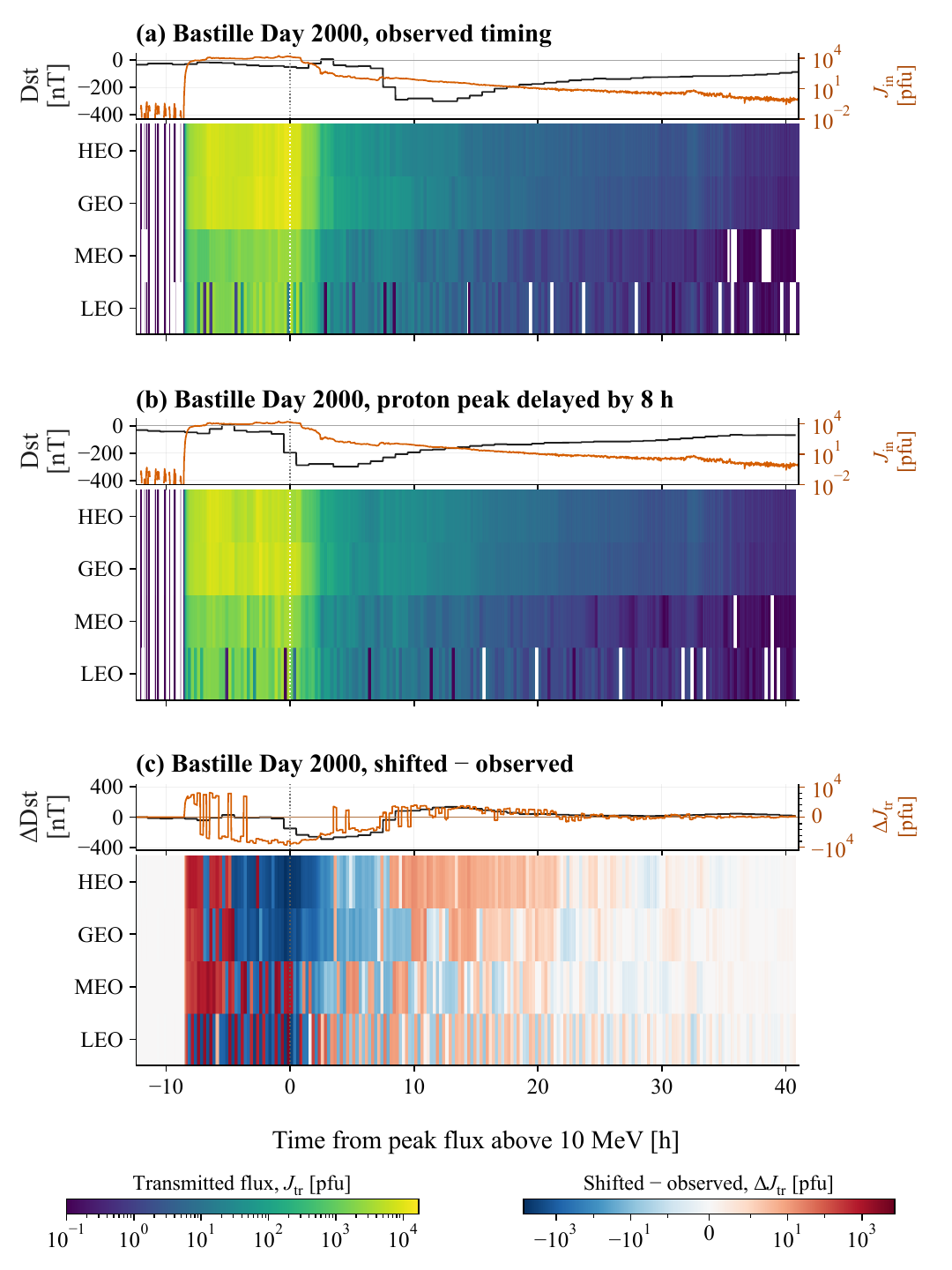}
    \caption{\textbf{Timing of the 100-year SEP profile relative to the Bastille Day storm.} For protons above 30~MeV, $J_{\rm in}$ is the incident flux and $J_{\rm tr}$ is the transmitted flux calculated with $R_{\mathrm{u}}$. White cells in (a) and (b) indicate zero or unavailable transmission.}
    \label{fig:conditional-scenario}
\end{figure}

The change in exposure depends on access throughout the event. Figure~\ref{fig:conditional-scenario} illustrates how the delay changes the transmitted flux before and after the proton peak for each orbital regime.

\FloatBarrier

\clearpage
\section{Discussion}
\label{sec:discussion}

\subsection{Extreme SEP levels}
\label{disc:levels}

\citeA{cliver_extreme_2022} report an omnidirectional proton fluence above 30~MeV of $4.3\times10^9$~protons~cm$^{-2}$ during the Bastille Day event of 14 July 2000, approximately 2\% below our 100-year estimate of $4.39\times10^9$~protons~cm$^{-2}$. Similarly, using the SAPPHIRE spectral parameters of \citeA{jiggens_updated_2018}, given in Appendix Table~\ref{tab:sapphire_band_parameters}, we obtain a 100-year fluence of $3.85\times10^9$~protons~cm$^{-2}$, which also falls within our 90\% bootstrap interval. However, considerably higher estimates have been reported in previous studies. Using GOES observations from 1987 to 2016, \citeA{gopalswamy_extreme_2018} estimated the 100-year fluence above 30~MeV to be $1.6\times10^{10}$ and $2.1\times10^{10}$~protons~cm$^{-2}$ using modified exponential and power-law fits, respectively. These differences may arise from the choice of statistical distribution, the period of observation and the identification of individual SEP events. Although resampling solar cycles allows us to account for variations in the frequency and magnitude of events between cycles, the event definition, flux calibration and statistical distribution remain unchanged throughout our analysis.

Our estimate of the 100-year peak proton flux above 10~MeV, $9.71\times10^4$~pfu, is close to the $10^5$~pfu threshold used by \citeA{noaa_space_weather_scales_2026} to classify an extreme solar radiation storm (S5). However, since the GOES measurements used in our analysis are calibrated against SEPEM, the estimated peak flux for a given event may differ from that reported by NOAA. As discussed in Section~\ref{method:sep-observations}, our peak flux estimates are generally lower than those in the operational catalog during the SEPEM period, while the opposite occurs during the GOES-16 period. Thus, the similarity between our 100-year estimate and the S5 threshold does not necessarily imply that an S5 storm occurs once every 100 years. Furthermore, since all protons above 10~MeV also have energies above 5~MeV, the integral flux above 10~MeV cannot exceed that above 5~MeV. However, after applying the respective calibration factors, this condition is violated in 21 of the 42 GOES-16 events, while another 5 events contain missing measurements. Consequently, only 16 events remain available for the analysis of temporal profiles. Moreover, in our analysis, we fail to quantify how a different calibration would affect the estimated return levels.

Although the seven historical profiles in Figure~\ref{fig:historical-profiles} are scaled to the same 100-year peak flux and event fluence above 10~MeV, only the Bastille Day profile is used to assess the effect of storm timing on satellite exposure. A longer SEP event may extend well into the recovery phase of a geomagnetic storm, when the cutoff rigidity has increased and fewer protons can reach the satellite. Thus, even when the proton flux peaks at the same stage of a geomagnetic storm, the total fluence reaching a satellite may differ considerably between events. Furthermore, the proton flux above 100~MeV is extrapolated using the spectral slope between 50 and 100~MeV. This extrapolation may be less appropriate for events with a relatively large proportion of high-energy protons, such as the ground-level enhancement of 23 February 1956 \cite{dyer_extreme_2018}. Reconstructing the proton spectrum of such events would allow us to examine how the energy distribution of solar protons affects satellite exposure across different orbits.

\subsection{Sensitivity to the external magnetic field model}
\label{disc:cutoff}

While the estimated geomagnetic shielding at geosynchronous altitude is similar for both magnetic field models at the peak proton flux, the differences become more pronounced as the geomagnetic storm intensifies. In particular, between the maximum solar wind dynamic pressure and minimum Dst, we estimate an increase in the number of geosynchronous longitudes with effective cutoff rigidities exceeding 0.239~GV using T01, while the opposite occurs using TS05.

These differences have implications for estimating satellite exposure to solar energetic particles, particularly for satellites operating on the nightside of Earth during severe geomagnetic disturbances. However, at both the maximum solar wind dynamic pressure and minimum Dst, the six solar wind history variables required by TS05 are derived primarily from averages in the Qin--Denton database \cite{qin_solar_2007}. The SAMPEX and MEPED measurements were made in LEO, where we compared the observed cutoff latitudes with those calculated using T01. To determine whether T01 or TS05 more accurately describes proton access on the nightside in GEO, we would need proton measurements there during the same phases of the storm.

When the calculated cutoff lies poleward of the observed boundary, the latitude range over which we estimate proton access is narrower than the range inferred from the measurements. Only 12 of the 120 calculated SAMPEX crossings lie within the latitude intervals obtained by varying the smoothing time. However, OTSO traces vertically incident protons, while the instruments accept protons from several directions. Furthermore, 367 of the 394 MEPED crossings used in the comparison occur during recovery, so the overall median largely reflects that phase of the storm.

Even where NAIRAS and OTSO agree on access for 30~MeV protons, the cutoff rigidities can differ. If both estimates remain below 0.239~GV, a decrease in the cutoff during the storm can allow lower energy protons to reach the same location without changing access at 30~MeV. Thus, agreement at one energy does not establish agreement across the proton spectrum.

\subsection{Transmitted proton fluence}
\label{disc:sensitivity}

During the Bastille Day event, 30~MeV protons have access to 53\% of the sampled GEO positions, while 79\% of the incident fluence above 30~MeV reaches GEO. The timing of access matters because a short period of low cutoff during the proton peak can contribute more to the event fluence than several hours of low cutoff during the decay. Furthermore, protons with sufficient energy can reach positions where 30~MeV protons are excluded.

The variation in access among the four events is greater in GEO and HEO than in LEO. However, the 12 configurations in each orbital regime sample different starting positions along only 3 orbits, so these percentages cannot be interpreted as the proportion of the satellite fleet exposed. Furthermore, at every position outside the modeled magnetopause, we extrapolate beyond the range of at least one input to the model of \citeA{shue_magnetopause_1998} when assigning full access.

We delayed the scaled Bastille Day profile by 8~h so that the proton flux above 10~MeV peaked at 20:30~UTC on 15 July 2000, while the interplanetary magnetic field was still strongly southward. With T01, we estimated that a smaller fraction of the incident fluence above 30~MeV reached GEO than with the original timing, while a larger fraction reached MEO. Although the 100-year return levels for peak flux and event fluence above 10~MeV were estimated separately, we used both to scale the Bastille Day profile. Thus, we cannot infer how often both levels are exceeded in the same event or how often the proton flux in such an event peaks while the interplanetary magnetic field is strongly southward.

\clearpage
\section{Conclusion}
\label{sec:conclusion}

Using measurements from 299 solar energetic particle (SEP) events over approximately 50 years, we estimate a 100-year peak proton flux of $9.71\times10^{4}$~pfu above 10~MeV. Above 30~MeV, the estimated 100-year fluence for a single event is $3.50\times10^{8}$~protons~cm$^{-2}$~sr$^{-1}$ ($4.39\times10^{9}$~protons~cm$^{-2}$ for isotropic arrival), while the corresponding annual fluence is $8.04\times10^{8}$~protons~cm$^{-2}$~sr$^{-1}$, approximately 2.3 times the estimate for a single event. Across the intervals examined for the four SEP events, 30~MeV protons could reach approximately 16\% of the sampled positions in LEO, while the proportion varied considerably more between events in GEO and HEO. However, the fluence reaching a satellite also depends on the proton flux at the time of access. During the Bastille Day event, for example, 30~MeV protons could reach 53\% of the sampled positions in GEO, yet 79\% of the incident fluence above 30~MeV reached the sampled GEO orbits.

In a separate calculation, we delayed the scaled Bastille Day profile by 8~h relative to the geomagnetic storm. With this delay, 67.4\% of the incident fluence above 30~MeV reached GEO compared with 78.8\% at the original timing, while the corresponding estimates for MEO were 24.1\% and 20.5\%, respectively. The direction of change was the same whether we used the lower, effective or upper cutoff rigidity. During the Bastille Day storm, the estimates of geomagnetic shielding obtained using T01 and TS05 differed most on the nightside in GEO when Dst reached its minimum. In LEO, the cutoff latitudes calculated for vertically incident protons were generally closer to the poles than those inferred from SAMPEX and MEPED measurements, although the differences varied with storm phase and magnetic local time. Furthermore, during the main phase of the Gannon storm, OTSO and NAIRAS agreed on proton access at 30~MeV over 92.3\% of the area compared.

Overall, the fraction of the incident proton fluence reaching a satellite depends on the energy of the protons, the satellite's orbit and the timing of the SEP event relative to the geomagnetic storm. Our estimates apply to vertically incident protons. To assess the likelihood of single event effects or the extent of displacement damage, we would also need to determine how the shielding around each component alters the energy spectrum of the incident particles and how the component responds to the radiation that reaches it.

\clearpage
\acknowledgments
This material is based upon work supported by the NSF National Center for Atmospheric Research, which is a major facility sponsored by the US National Science Foundation under Cooperative Agreement No. $1852977$. The project upon which this article is based was funded through the NSF NCAR Early-Career Faculty Innovator Program under the same Cooperative Agreement. We also gratefully acknowledge funding from the ChronoStorm NSF RAPID grant (\#$2434136$), co-funded by the GEO/AGS Space Weather Research and the ENG/CMMI Humans, Disasters, and the Built Environment programs. 

We also thank Paul O'Brien (The Aerospace Corporation) for reading an earlier version of this manuscript and for his invaluable contributions to the radiation environment methodology.

\section*{Open Research}

We used Python for data collection, modeling, and analysis, including the calculation of geomagnetic cutoff rigidities with OTSO through OTSOpy \cite{larsen_otso_2023}. Satellite orbital elements were obtained from Space-Track (\url{https://www.space-track.org}) and supplemented with catalog information from Jonathan's Space Report (\url{https://www.planet4589.org}).

The proton flux measurements for 1974--2017 were obtained under license from the SEPEM Reference Data Set v3.2 \cite{crosby_sepem_2015}, while subsequent GOES observations were obtained from NOAA. Interplanetary and geomagnetic parameters were obtained from NASA/GSFC OMNI \cite{nasa_omniweb} and the World Data Center for Geomagnetism, Kyoto. The Zenodo DOI for the data used in this work is \url{https://doi.org/10.5281/zenodo.25362595}, and the GitHub repository for the analysis code is \url{https://github.com/denniesbor/SSWIRA}.

\section*{Conflict of Interest}
The authors declare that this research was conducted in the absence of any commercial or financial relationships that could be construed as a potential conflict of interest.

\clearpage
\begingroup
\setlength{\bibitemsep}{0pt plus 0.3pt minus 1pt}
\bibliography{references}
\endgroup

\clearpage
\appendix
\raggedbottom

\section{Estimation of extreme proton flux and fluence}
\label{app:diagnostics}

\begin{figure}[H]
    \centering
    \includegraphics[width=\textwidth]{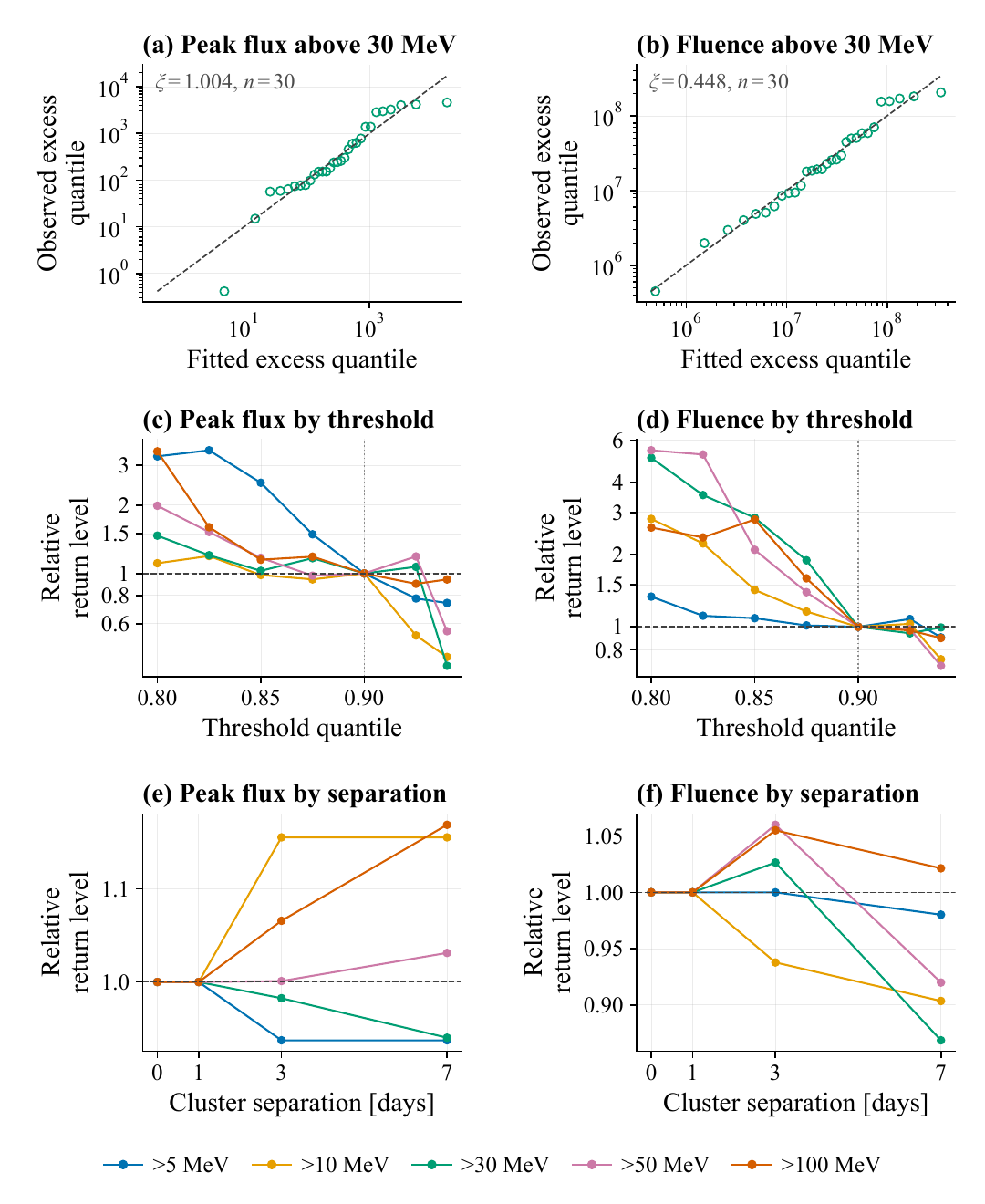}
    \caption{\textbf{GPD fits above 30~MeV and sensitivity of the 100-year estimates.} In (c)--(f), each estimate is divided by the corresponding estimate at the 90th percentile with all events considered separately.}
    \label{fig:app-extreme-diagnostics}
\end{figure}

For protons above 30~MeV, the peak flux exceeds the 90th percentile in 30 of the examined 299 solar energetic particle (SEP) events whereas, the event fluence exceeds its 90th percentile in 30 events. To assess the fit of the generalized Pareto distribution (GPD), the 90th percentile of each quantity is subtracted from its 30 largest values, and the resulting excesses are arranged from smallest to largest with each individual value compared with the value expected at the same percentile of the fitted distribution, as shown in Figures~\ref{fig:app-extreme-diagnostics}a and~\ref{fig:app-extreme-diagnostics}b.

The choice of threshold determines the number of observations used to estimate the 100-year peak flux and event fluence. For example, above 30~MeV, 60 observations of event fluence exceed the 80th percentile, compared with 30 at the 90th percentile and 18 at the 94th percentile. The corresponding estimates of the 100-year event fluence are $1.77\times10^9$, $3.50\times10^8$ and $3.48\times10^8$ protons~cm$^{-2}$~sr$^{-1}$, respectively. Thus, at the 80th percentile, the estimate is approximately 5 times as large as at the 90th percentile, while the estimates at the 90th and 94th percentiles differ by less than 1\%, as shown in Figures~\ref{fig:app-extreme-diagnostics}c and~\ref{fig:app-extreme-diagnostics}d.

Furthermore, several SEP events may occur within a few days of one another. To assess their effect on the 100-year estimates, successive events are grouped when their peak fluxes above 10~MeV occur no more than 1 day apart. Similarluy, the same grouping is then applied to separations of up to 3 and 7 days, whereby, within each group, only the largest peak flux and the largest event fluence are retained for the respective fits. With the original thresholds held fixed, the 100-year estimates for the grouped events are compared with those for all 299 events in Figures~\ref{fig:app-extreme-diagnostics}e and~\ref{fig:app-extreme-diagnostics}f. For example, with a maximum separation of 7 days, the 100-year event fluence above 30~MeV is about 13\% lower than when all events are considered separately.

The 100-year estimates in this study are compared with those from the Solar Accumulated and Peak Proton and Heavy Ion Radiation Environment (SAPPHIRE) model using the spectral parameters reported by \citeA{jiggens_updated_2018}. Since the SAPPHIRE spectra are expressed in terms of rigidity, the kinetic energy $E$ of a proton is first converted to its rigidity $R$,
\[
R(E)=10^{-3}\sqrt{E(E+2m_pc^2)}~\mathrm{GV},
\]
where $E$ is in MeV and the proton rest energy is $m_pc^2=938.272$~MeV. For example, a proton with an energy of 30~MeV has a rigidity of 0.239~GV. Thus, the peak flux and event fluence above 30~MeV are obtained by integrating the respective SAPPHIRE spectra above 0.239~GV using the Band parameters in Table~\ref{tab:sapphire_band_parameters}. For isotropic arrival, the omnidirectional fluence is $4\pi$ times the fluence per steradian.

Above 30~MeV, the estimated 100-year peak flux in this study is approximately twice the SAPPHIRE estimate, while the corresponding estimate of event fluence is 14\% greater, as indicated in Table~\ref{tab:sapphire_comparison}. Both SAPPHIRE estimates lie within the corresponding 90\% bootstrap intervals obtained in this study.

\begin{table}[H]
    \centering
    \caption{\textbf{Comparison with SAPPHIRE for a return period of 100 years.} Peak flux is in particle flux units (pfu) and fluence in protons~cm$^{-2}$~sr$^{-1}$. Each ratio is the estimate from this study divided by the SAPPHIRE estimate. The SAPPHIRE spectra used here describe individual events, so the comparison excludes annual fluence.}
    \label{tab:sapphire_comparison}
    \vspace{2mm}
    \footnotesize
    \setlength{\tabcolsep}{2.2pt}
    \renewcommand{\arraystretch}{0.95}
    \begin{tabular*}{0.99\linewidth}{@{}lc@{\extracolsep{\fill}}rrr@{}}
        \hline
        \textbf{Quantity}
        & \textbf{$E$ (MeV)}
        & \textbf{This study (90\% interval)}
        & \textbf{SAPPHIRE}
        & \textbf{Ratio} \\
        \hline
        Event peak flux
        & $>10$
        & $9.71\times10^{4}$ ($3.43\times10^{4}$ to $1.85\times10^{5}$)
        & $5.06\times10^{4}$
        & 1.920 \\

        Event peak flux
        & $>30$
        & $1.72\times10^{4}$ ($5.84\times10^{3}$ to $2.65\times10^{4}$)
        & $8.32\times10^{3}$
        & 2.066 \\

        Event peak flux
        & $>100$
        & $5.88\times10^{2}$ ($1.58\times10^{2}$ to $9.53\times10^{2}$)
        & $6.44\times10^{2}$
        & 0.913 \\

        Event fluence
        & $>10$
        & $1.83\times10^{9}$ ($1.00\times10^{9}$ to $2.35\times10^{9}$)
        & $1.68\times10^{9}$
        & 1.092 \\

        Event fluence
        & $>30$
        & $3.50\times10^{8}$ ($1.48\times10^{8}$ to $6.33\times10^{8}$)
        & $3.06\times10^{8}$
        & 1.141 \\

        Event fluence
        & $>100$
        & $1.79\times10^{7}$ ($8.33\times10^{6}$ to $3.00\times10^{7}$)
        & $1.90\times10^{7}$
        & 0.943 \\

        Annual fluence
        & $>30$
        & $8.04\times10^{8}$ ($8.18\times10^{7}$ to $1.34\times10^{9}$)
        & --
        & -- \\
        \hline
    \end{tabular*}
\end{table}

\begin{table}[H]
    \centering
    \caption{\textbf{SAPPHIRE Band parameters for event fluence and peak flux from Table~8 of \citeA{jiggens_updated_2018}.} At all return periods, $\gamma_b=5.70$ for event fluence and $\gamma_b=5.25$ for peak flux.}
    \label{tab:sapphire_band_parameters}
    \vspace{2mm}
    \footnotesize
    \setlength{\tabcolsep}{2.2pt}
    \renewcommand{\arraystretch}{0.95}
    \begin{tabular*}{0.99\linewidth}{@{}r @ {\extracolsep{\fill}} rrrrrr@{}}
    \hline
    \textbf{Return period} & \multicolumn{2}{c}{$\boldsymbol{\gamma_a}$} & \multicolumn{2}{c}{$\boldsymbol{R_0}$ (GV)} & \multicolumn{2}{c}{$\boldsymbol{C}$} \\
    \textbf{(years)} & \textbf{Fluence} & \textbf{Peak} & \textbf{Fluence} & \textbf{Peak} & \textbf{Fluence} & \textbf{Peak} \\
    \hline
    10 & 0.85 & 2.55 & 0.0722 & 0.13 & $1.33 \times 10^{10}$ & $6.03 \times 10^{3}$ \\
    20 & 0.71 & 2.35 & 0.0701 & 0.121 & $2.81 \times 10^{10}$ & $1.55 \times 10^{4}$ \\
    50 & 0.56 & 2.18 & 0.0681 & 0.114 & $5.85 \times 10^{10}$ & $3.58 \times 10^{4}$ \\
    100 & 0.48 & 2.09 & 0.0671 & 0.111 & $8.73 \times 10^{10}$ & $5.64 \times 10^{4}$ \\
    300 & 0.38 & 1.99 & 0.0658 & 0.107 & $1.45 \times 10^{11}$ & $9.6 \times 10^{4}$ \\
    1000 & 0.315 & 1.9 & 0.065 & 0.105 & $2.14 \times 10^{11}$ & $1.53 \times 10^{5}$ \\
    10000 & 0.195 & 1.77 & 0.0636 & 0.101 & $3.95 \times 10^{11}$ & $2.96 \times 10^{5}$ \\
    \hline
    \end{tabular*}
\end{table}

\section{Estimating the proton cutoff latitude from satellite measurements}
\label{app:extraction}

\subsection{Identifying the cutoff latitude during a polar pass}

A satellite may cross the proton cutoff boundary twice during a polar pass. To apply the same criterion to both crossings, each part of the pass is examined from the pole toward the equator. Thus, measurements taken as the satellite approaches the pole are considered in reverse order. The cutoff occurs where the smoothed proton flux decreases to half the mean flux over the polar cap.

For the Bastille Day event in July 2000, the proton flux measurements between 27.4 and 37.4~MeV are from the Proton/Electron Telescope (PET) aboard the Solar, Anomalous, and Magnetospheric Particle Explorer (SAMPEX). The polar mean is calculated from at least 30 valid measurements at absolute invariant latitudes of $70^\circ$ or greater, while the flux along the pass is smoothed using a centered 126~s moving average.

A temporary decrease in proton flux can occur before the satellite crosses the boundary. The smoothed flux must therefore remain below half the polar mean for 5 consecutive measurements and for at least 85\% of the remaining valid measurements. The count restarts after a missing measurement, while the search continues toward the equator if the decrease is temporary.

For the Gannon storm in May 2024, the proton flux measurements at a nominal energy of 25~MeV are from the P1 channel of the Medium Energy Proton and Electron Detector (MEPED) aboard NOAA-15, NOAA-18, NOAA-19, MetOp-B and MetOp-C. The polar mean is calculated from at least 180~s of valid measurements poleward of $70^\circ$ magnetic latitude and must be at least 0.1~protons~cm$^{-2}$~s$^{-1}$~sr$^{-1}$~MeV$^{-1}$.

As for SAMPEX, the flux is smoothed using a centered 126~s moving average. However, each interval must contain at least 30~s of data, and the measurements on either side of gaps longer than 60~s are smoothed separately. The search extends to $45^\circ$ magnetic latitude in each hemisphere. For a crossing to be accepted, the flux must remain below half the polar mean for at least 30 consecutive seconds and for at least 85\% of the remaining expected measurements. The 30~s count restarts after a missing measurement.

For both instruments, the crossing time is estimated by interpolation between the measurements immediately above and below half the polar mean. To assess how the duration of the moving average affects the estimated cutoff latitude, the calculation is repeated using 66 and 246~s in addition to 126~s.

\subsection{Comparison of observed and calculated cutoff latitudes}
\label{app:observed-cutoffs}

For each pass, the cutoff latitude for vertically incident protons is calculated using the Oulu Open-source geomagneToSphere prOpagation tool (OTSO) and the Tsyganenko 2001 (T01) magnetic field model. The proton energies of 30~MeV for SAMPEX and 25~MeV for MEPED correspond to rigidities of 0.239 and 0.218~GV, respectively.

To compare crossings in both hemispheres, the absolute solar magnetic latitude of the observed crossing is subtracted from that of the calculated crossing. Thus, a positive difference means that the calculated boundary lies closer to the pole than the observed boundary.

\begin{figure}[H]
    \centering
    \includegraphics[width=\textwidth]{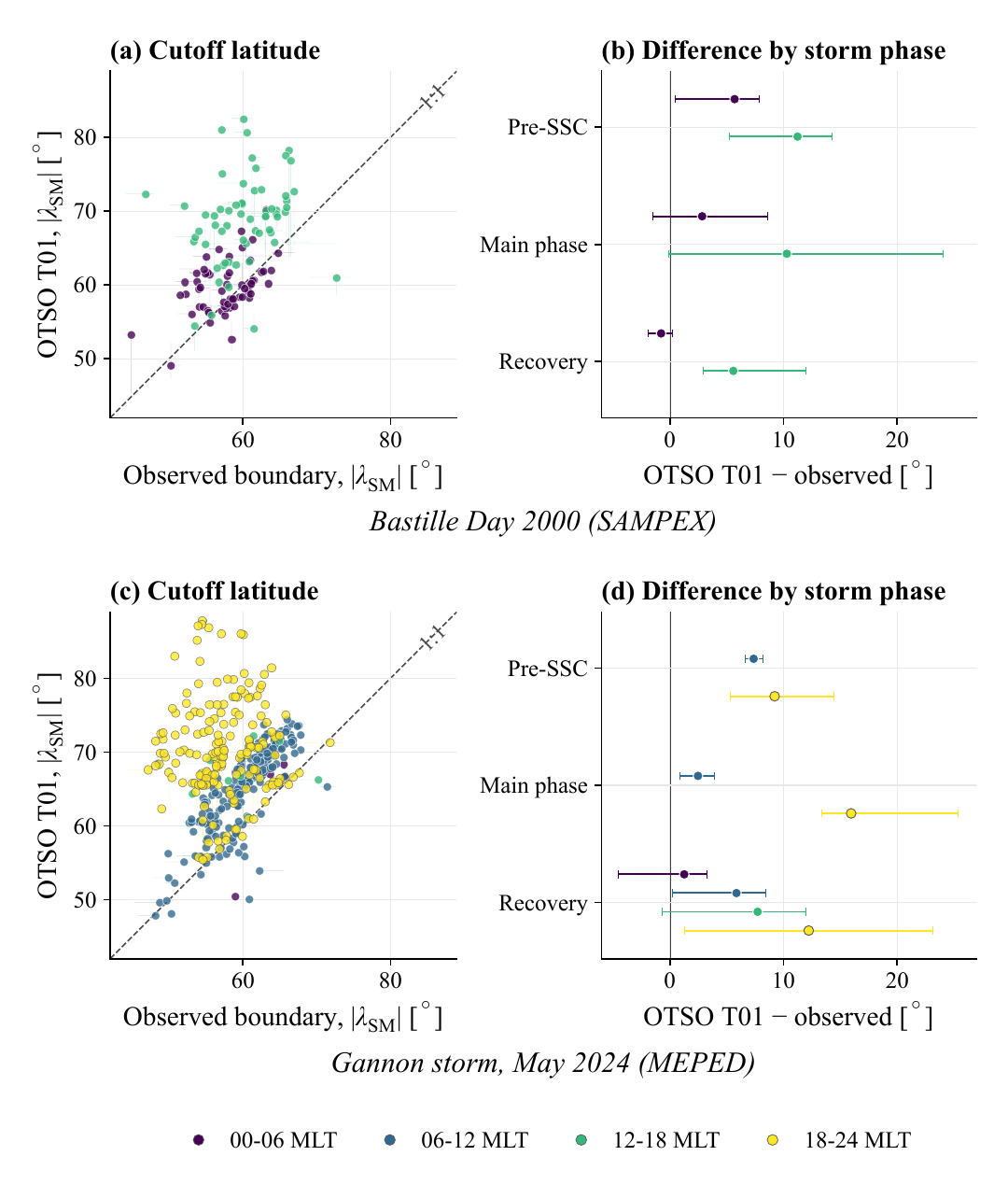}
    \caption{\textbf{Observed and calculated proton cutoff latitudes.} In (a) and (c), the horizontal ranges correspond to the three averaging intervals and the vertical ranges to the lower and upper cutoff rigidities. In (b) and (d), differences by storm phase and magnetic local time (MLT) are given as medians with the 10th and 90th percentiles.}
    \label{fig:app-observation-otso-validation}
\end{figure}

For the 120 SAMPEX and 394 MEPED crossings with both observed and calculated cutoff latitudes, the median differences are $5.44^\circ$ and $7.12^\circ$, respectively, as shown in Figure~\ref{fig:app-observation-otso-validation} and Table~\ref{tab:observation_otso_validation}. For SAMPEX, the 0.020~GV increment used in the rigidity calculation can shift the estimated boundary poleward by up to approximately $0.7^\circ$.

During the Gannon storm, 367 of the 394 crossings occur during recovery. Thus, the overall median largely reflects conditions during recovery. Between 00 and 06 magnetic local time during recovery, the median difference is $1.26^\circ$ for 5 crossings, while between 18 and 24 magnetic local time during the main phase it is $15.95^\circ$ for 6 crossings.

\begin{table}[H]
    \centering
    \caption{\textbf{Differences between calculated and observed absolute solar magnetic latitudes by storm phase.} The counts include all observed crossings ($N_{\mathrm{obs}}$), those within the storm phases ($N_{\mathrm{phase}}$), those with complete T01 inputs ($N_{\mathrm{drv}}$) and those with a calculated crossing ($N_{\mathrm{tr}}$). SSC denotes sudden storm commencement. P10 and P90 are the 10th and 90th percentiles of $\lvert\Lambda_{\mathrm{OTSO}}\rvert-\lvert\Lambda_{\mathrm{obs}}\rvert$.}
    \label{tab:observation_otso_validation}
    \vspace{2mm}
    \footnotesize
    \setlength{\tabcolsep}{2.2pt}
    \renewcommand{\arraystretch}{0.95}
    \begin{tabular*}{0.99\linewidth}{@{}l@{\extracolsep{\fill}}lrrrrrc@{}}
    \hline
    \textbf{Source} & \textbf{Phase} & \textbf{$N_{\mathrm{obs}}$} & \textbf{$N_{\mathrm{phase}}$} & \textbf{$N_{\mathrm{drv}}$} & \textbf{$N_{\mathrm{tr}}$} & \textbf{Median ($^\circ$)} & \textbf{P10 to P90 ($^\circ$)} \\
    \hline
    SAMPEX PET & All & 129 & 125 & 125 & 120 & +5.44 & -1.1 to +13.3 \\
    SAMPEX PET & Before SSC & -- & 51 & 51 & 50 & +7.37 & +2.3 to +13.3 \\
    SAMPEX PET & Main phase & -- & 22 & 22 & 20 & +4.92 & -1.5 to +19.2 \\
    SAMPEX PET & Recovery & -- & 52 & 52 & 50 & +0.38 & -1.6 to +7.4 \\
    POES/MetOp MEPED & All & 704 & 704 & 396 & 394 & +7.12 & +0.9 to +18.8 \\
    POES/MetOp MEPED & Before SSC & -- & 21 & 12 & 12 & +7.37 & +6.1 to +13.8 \\
    POES/MetOp MEPED & Main phase & -- & 67 & 16 & 15 & +3.21 & +1.2 to +18.0 \\
    POES/MetOp MEPED & Recovery & -- & 616 & 368 & 367 & +7.10 & +0.8 to +19.0 \\
    \hline
    \end{tabular*}
\end{table}

\section{Comparison of global maps of cutoff rigidity}
\label{app:nairas}

\begin{figure}[H]
    \centering
    \includegraphics[width=\textwidth]{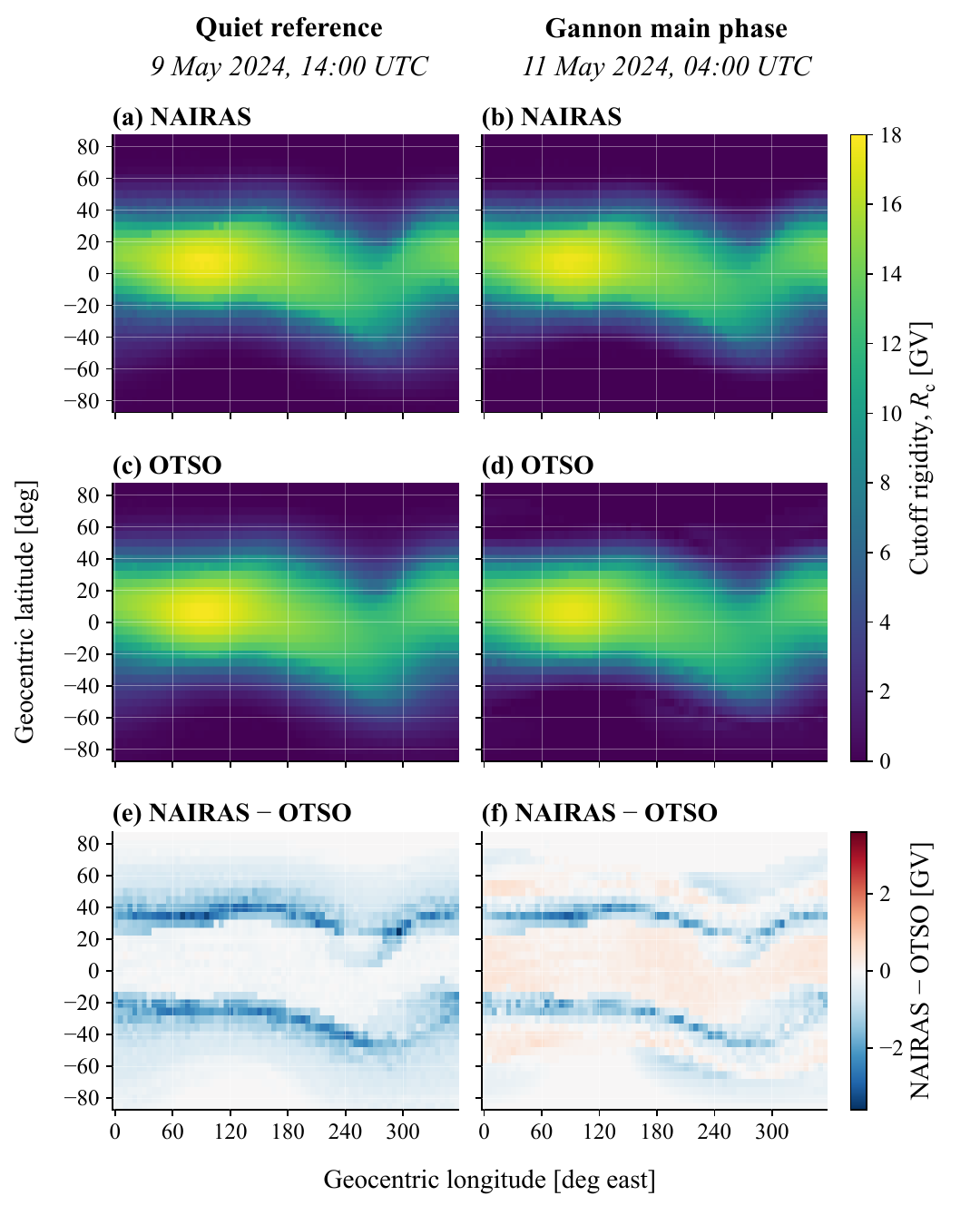}
    \caption{\textbf{Vertical cutoff rigidity from NAIRAS and OTSO at $1.003\,R_E$.}}
    \label{fig:app-nairas-otso-comparison}
\end{figure}

For the Gannon storm, the vertical cutoff rigidities from the Nowcast of Aerospace Ionizing Radiation System (NAIRAS) and OTSO are compared at the same 2,520 locations, each at a distance of 1.003 Earth radii ($R_E$) from Earth's center. The two sets of maps in Figure~\ref{fig:app-nairas-otso-comparison} correspond to quiet conditions at 14:00~UTC on 9 May 2024 and the main phase of the storm at 04:00~UTC on 11 May 2024.

Since the meridians converge toward the poles, a $5^\circ$ by $5^\circ$ area near the equator is larger than one at high latitude. Thus, in calculating the global mean cutoff rigidity, each location is weighted by the cosine of its geocentric latitude. Between the two times, the mean cutoff rigidity decreases by 0.351~GV in NAIRAS and 0.812~GV in OTSO, as indicated in Table~\ref{tab:nairas_otso_comparison}.

However, two different cutoff rigidities can imply the same access for a proton of a given energy. For example, a 30~MeV proton can reach a location if its rigidity of 0.239~GV exceeds both the NAIRAS cutoff and the upper cutoff calculated with OTSO. Locations where access is undetermined in OTSO are excluded. NAIRAS and OTSO agree on the presence or absence of access for 30~MeV protons over 96.1\% of the remaining area under quiet conditions and 92.3\% during the main phase of the storm.

The percentage of the area where the NAIRAS cutoff lies between the lower and upper OTSO cutoffs, $R_{\mathrm{l}}$ and $R_{\mathrm{u}}$, is also given in Table~\ref{tab:nairas_otso_comparison}. For the change from quiet to storm conditions, the corresponding percentage is the fraction of the total area where the change in the NAIRAS cutoff lies between $R_{\mathrm{l,storm}}-R_{\mathrm{u,quiet}}$ and $R_{\mathrm{u,storm}}-R_{\mathrm{l,quiet}}$.

\begin{table}[H]
    \centering
    \caption{\textbf{Differences in cutoff rigidity between NAIRAS and OTSO.} The difference $\Delta R_{\mathrm{c}}$ is the NAIRAS cutoff minus the OTSO cutoff. The last row gives the change from quiet to storm conditions. Agreement on access at 30~MeV is calculated only where access in OTSO is either allowed or blocked.}
    \label{tab:nairas_otso_comparison}
    \vspace{2mm}
    \footnotesize
    \setlength{\tabcolsep}{2.2pt}
    \renewcommand{\arraystretch}{0.95}
    \begin{tabular*}{0.99\linewidth}{@{}l@{\extracolsep{\fill}}rrrrrr@{}}
    \hline
    \textbf{Comparison} & \textbf{$N$} & \shortstack[c]{\textbf{Mean}\\$\boldsymbol{\Delta R_{\mathrm{c}}}$} & \shortstack[c]{\textbf{Median}\\$\boldsymbol{\Delta R_{\mathrm{c}}}$} & \shortstack[c]{\textbf{Median}\\$\boldsymbol{|\Delta R_{\mathrm{c}}|}$} & \shortstack[c]{\textbf{Within}\\\textbf{OTSO range}} & \shortstack[c]{\textbf{Access}\\\textbf{agreement}} \\
    & & \multicolumn{3}{c}{\textbf{GV}} & \multicolumn{2}{c}{\textbf{\%}} \\
    \hline
    \shortstack[l]{Quiet\\9 May 2024, 14:00 UTC} & 2,520 & $-0.654$ & $-0.474$ & 0.474 & 4.0 & 96.1 \\
    \shortstack[l]{Gannon main phase\\11 May 2024, 04:00 UTC} & 2,520 & $-0.192$ & $+0.000$ & 0.280 & 33.9 & 92.3 \\
    Gannon $-$ quiet & 2,520 & $+0.461$ & $+0.396$ & 0.405 & 28.9 & -- \\
    \hline
    \end{tabular*}
\end{table}

\section{Proton access and fluence along satellite orbits}
\label{app:direct-calculations}

For the Bastille Day event in July 2000 and the Gannon storm in May 2024, proton access is calculated throughout each event. However, for the November 2001 and September 2017 events, gaps in the solar wind and geomagnetic inputs limit the calculations to the continuous intervals around the proton peaks given in Table~\ref{tab:direct-storm-support}.

The position of the magnetopause is estimated from the solar wind dynamic pressure and the north--south component of the interplanetary magnetic field ($B_z$). For 42.1\% of the samples during the Gannon storm, one or both quantities lie outside the range used by \citeA{shue_magnetopause_1998} to fit their model. Thus, although the position of the magnetopause is extrapolated for less than half of the samples, 72.5\% of the incident fluence above 30~MeV arrives during these intervals.

\begin{table}[H]
    \centering
    \caption{\textbf{Event intervals and incident proton fluence above 30~MeV ($\Phi_{30}$).} Times are in UTC. The last two columns give the percentages of samples and fluence for which the magnetopause position is extrapolated.}
    \label{tab:direct-storm-support}
    \vspace{2mm}
    \footnotesize
    \setlength{\tabcolsep}{2.2pt}
    \renewcommand{\arraystretch}{0.95}
    \begin{tabular*}{0.99\linewidth}{@{}ll@{\hspace{6pt}}l@{\extracolsep{\fill}}rrr@{}}
    \hline
    \textbf{Event} & \textbf{Coverage} & \shortstack[c]{\textbf{Analyzed}\\\textbf{interval}} & $\boldsymbol{\Phi_{30}}$ & \textbf{Samples (\%)} & $\boldsymbol{\Phi_{30}}$ \textbf{(\%)} \\
    & & & \shortstack[c]{\textbf{(protons cm$^{-2}$}\\\textbf{sr$^{-1}$)}} & \multicolumn{2}{c}{\shortstack[c]{\textbf{Shue inputs outside}\\\textbf{fitted range}}} \\
    \hline
    Bastille Day 2000 & \shortstack[l]{Full\\event} & \shortstack[l]{2000-07-13 22:45\\to 2000-07-20 17:00} & $2.12 \times 10^{8}$ & 17.5 & 32.9 \\
    November 2001 & \shortstack[l]{Interval with\\complete inputs} & \shortstack[l]{2001-11-22 10:55\\to 2001-11-28 05:50} & $3.59 \times 10^{7}$ & 12.0 & 20.0 \\
    September 2017 & \shortstack[l]{Interval with\\complete inputs} & \shortstack[l]{2017-09-04 12:30\\to 2017-09-10 00:55} & $6.66 \times 10^{5}$ & 23.8 & 18.8 \\
    Gannon 2024 & \shortstack[l]{Full\\event} & \shortstack[l]{2024-05-10 01:05\\to 2024-05-13 12:35} & $1.60 \times 10^{6}$ & 42.1 & 72.5 \\
    \hline
    \end{tabular*}
\end{table}

The four orbital regimes are low Earth orbit (LEO), medium Earth orbit (MEO), geosynchronous orbit (GEO) and highly elliptical orbit (HEO). For each regime, 3 orbits are selected with 4 starting positions along each orbit. The cutoff rigidity is calculated at 5-minute intervals for each of the 48 configurations.

During the Bastille Day event, the rigidity of a 30~MeV proton exceeds the upper cutoff at 52.7\% of the sampled positions in GEO, as indicated in Table~\ref{tab:direct-storm-transmission}. However, the proton flux varies throughout the event, and protons with energies greater than 30~MeV may still reach the satellite when 30~MeV protons cannot. With the effective cutoff rigidity, the estimated fraction of the incident fluence above 30~MeV that reaches these orbits is 78.7\%.

\begin{table}[H]
    \centering
    \caption{\textbf{Access at 30~MeV and the fraction of incident fluence transmitted above 30~MeV.} The ratios are calculated using the upper ($R_{\mathrm{u}}$), effective ($R_{\mathrm{c}}$) and lower ($R_{\mathrm{l}}$) cutoffs. Full transmission is assigned to positions outside the magnetopause (MP). At each of these positions, at least one input to the magnetopause model lies outside its fitted range.}
    \label{tab:direct-storm-transmission}
    \vspace{2mm}
    \footnotesize
    \setlength{\tabcolsep}{2.2pt}
    \renewcommand{\arraystretch}{0.95}
    \begin{tabular*}{0.99\linewidth}{@{}ll@{\extracolsep{\fill}}rrrrrrr@{}}
    \hline
    \textbf{Event} & \textbf{Orbit} & \multicolumn{4}{c}{\textbf{Access state (\%)}} & \multicolumn{3}{c}{$\boldsymbol{\Phi_{30}^{\mathrm{trans}}/\Phi_{30}^{\mathrm{inc}}}$} \\
    & & \textbf{Access} & \textbf{Undet.} & \textbf{Blocked} & \textbf{Outside MP} & $\boldsymbol{R_{\mathrm{u}}}$ & $\boldsymbol{R_{\mathrm{c}}}$ & $\boldsymbol{R_{\mathrm{l}}}$ \\
    \hline
    Bastille Day 2000 & LEO & 15.4 & 1.1 & 83.5 & 0.0 & 0.168 & 0.176 & 0.183 \\
     & MEO & 12.8 & 4.4 & 82.8 & 0.1 & 0.171 & 0.197 & 0.239 \\
     & GEO & 52.7 & 10.2 & 36.6 & 0.5 & 0.727 & 0.787 & 0.834 \\
     & HEO & 59.0 & 7.7 & 33.0 & 0.3 & 0.717 & 0.752 & 0.788 \\
    November 2001 & LEO & 15.8 & 0.7 & 83.5 & 0.0 & 0.168 & 0.171 & 0.176 \\
     & MEO & 13.0 & 3.2 & 83.8 & 0.1 & 0.165 & 0.179 & 0.211 \\
     & GEO & 53.1 & 8.8 & 37.3 & 0.8 & 0.672 & 0.705 & 0.759 \\
     & HEO & 58.6 & 7.2 & 33.9 & 0.4 & 0.661 & 0.686 & 0.729 \\
    September 2017 & LEO & 16.2 & 0.7 & 83.1 & 0.0 & 0.169 & 0.174 & 0.183 \\
     & MEO & 13.1 & 3.3 & 83.6 & 0.0 & 0.184 & 0.206 & 0.236 \\
     & GEO & 55.6 & 8.4 & 36.0 & 0.0 & 0.639 & 0.682 & 0.739 \\
     & HEO & 59.1 & 7.4 & 33.5 & 0.0 & 0.629 & 0.680 & 0.728 \\
    Gannon 2024 & LEO & 16.3 & 1.0 & 82.7 & 0.0 & 0.207 & 0.214 & 0.230 \\
     & MEO & 13.5 & 6.5 & 79.2 & 0.9 & 0.278 & 0.318 & 0.409 \\
     & GEO & 46.6 & 11.2 & 37.6 & 4.6 & 0.617 & 0.659 & 0.740 \\
     & HEO & 50.4 & 10.1 & 37.7 & 1.8 & 0.526 & 0.590 & 0.707 \\
    \hline
    \end{tabular*}
\end{table}

For geosynchronous satellite 19548, exposure is calculated separately using the scaled 100-year proton profile and the observed timing of the Bastille Day storm. With the effective cutoff, 30~MeV protons can reach the satellite during 1,530 of the 3,210 minutes, or 47.7\% of the time. However, 91.1\% of the incident fluence above 30~MeV arrives during those minutes. During the remaining minutes, protons of higher energy contribute a further 2.7\% of the incident fluence. Thus, 93.8\% of the incident fluence above 30~MeV reaches the satellite.

For the same satellite, the ratios of transmitted to incident fluence above 5, 10, 30, 50 and 100~MeV are 0.938, 0.934, 0.938, 0.999 and 1.000, respectively.

\begin{figure}[H]
    \centering
    \includegraphics[width=\textwidth]{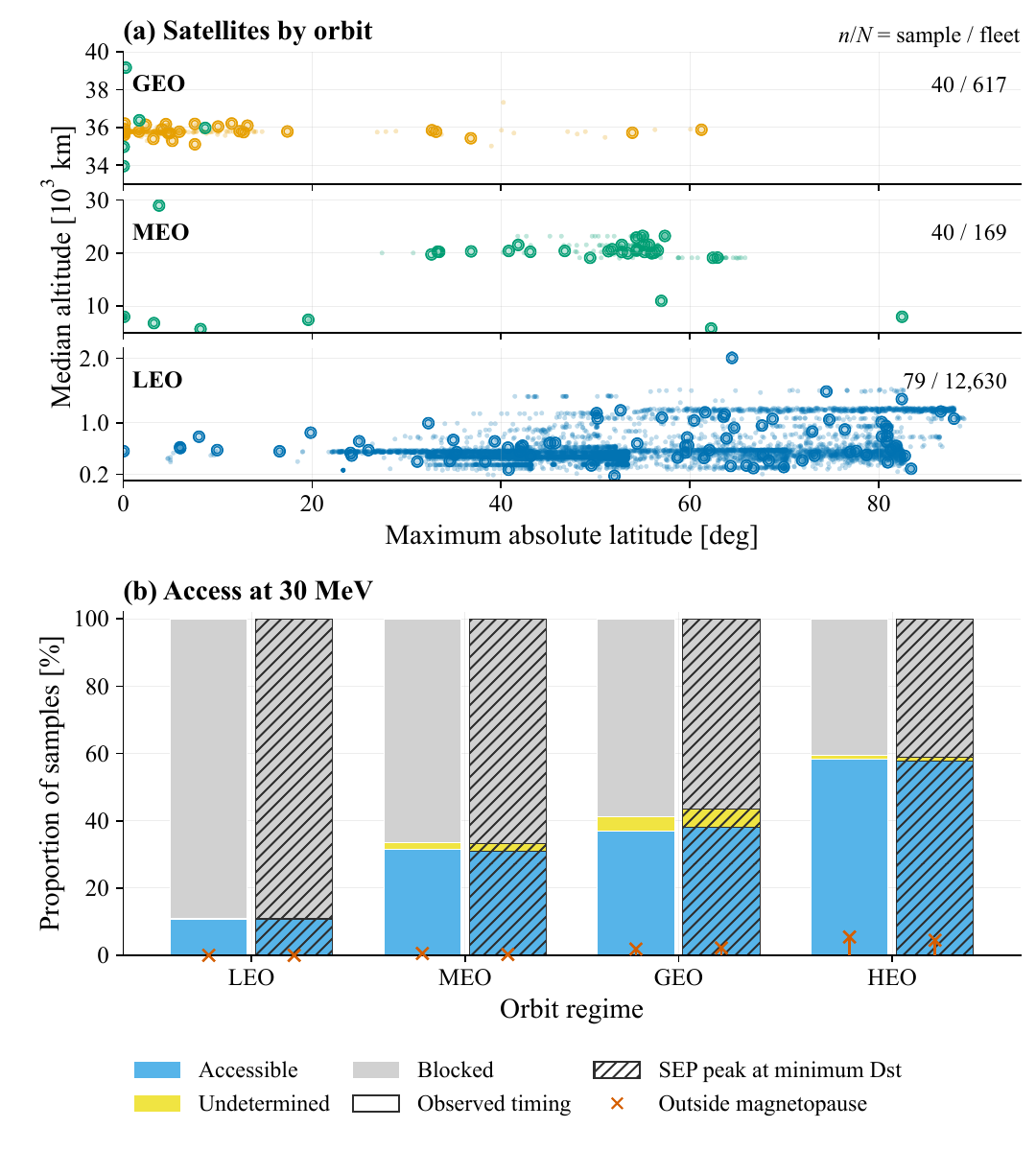}
    \caption{\textbf{Proton access at 30~MeV during the Bastille Day event.} The 32 HEO satellites and one LEO satellite with no calculated position are omitted from (a). In (b), each of the 38,009 pairs has equal weight.}
    \label{fig:app-satellite-sampling}
\end{figure}

During the Bastille Day storm, the proton flux above 10~MeV peaks 11.5~h before the minimum in the disturbance storm time (Dst) index. For 191 satellites, proton access is calculated at 15-minute intervals with this timing and again with the proton peak coinciding with minimum Dst. Each of the 38,009 pairs in Figure~\ref{fig:app-satellite-sampling}b corresponds to the same satellite and the same time relative to the proton peak.

For the 48 orbital configurations in Figure~\ref{fig:conditional-scenario}, the scaled proton profile is delayed by 8~h relative to the observed timing, while the geomagnetic conditions and satellite trajectories remain unchanged.

\section{Satellite positions and coordinate transformations}
\label{app:coordinate-systems}

Since a satellite may cross the cutoff boundary between two successive measurements, both positions are expressed in Earth-fixed Cartesian coordinates and each component is interpolated to the observed crossing time. The solar magnetic latitude and magnetic local time of the observed crossing are calculated from this position. The modeled crossing is located independently by interpolating between successive OTSO calculations along the same pass to find where the effective cutoff equals the proton rigidity.

For SAMPEX, the radius, geographic longitude and geocentric latitude are obtained from the orbit files, while for the POES and MetOp satellites, the geodetic latitude, longitude and height are recorded with the MEPED measurements. Since the latter files do not specify the reference ellipsoid, the World Geodetic System 1984 (WGS84) ellipsoid is used. The calculation is repeated with WGS72 to assess how the choice of ellipsoid affects the estimated latitude.

For both the satellite trajectories and the historical cutoff calculations in Section~\ref{method:cutoff}, latitude, longitude and height relative to WGS84 are specified using the geodetic option in OTSO.

For the NAIRAS maps, the geocentric latitude is $90^\circ$ minus the colatitude, and the OTSO cutoff is calculated at the same radius, latitude and longitude. Transformations that depend on Earth's rotation or magnetic field are performed with SpacePy \cite{morley_spacepy_2011} and OTSO at the UTC time of each position or map.

Finally, the proton flux at each energy threshold is paired with the cutoff rigidity at the same time. The OMNI $B_y$ and $B_z$ components remain in geocentric solar magnetospheric coordinates. In addition to solar wind dynamic pressure and Dst, the history terms $G_1$ and $G_2$ are used for T01, while $W_1$ through $W_6$ are used for TS05.

In SpacePy and OTSO, GEO denotes the Earth-fixed geographic coordinate system, while elsewhere in this paper GEO refers to geosynchronous orbit.

\FloatBarrier

\end{document}